\documentclass[11pt]{article}
\usepackage[letterpaper,margin=.72in]{geometry}
\usepackage{amsmath,amssymb,amsthm,mathtools,microtype}
\usepackage{tikz-cd}
\usetikzlibrary{arrows.meta,decorations.pathreplacing,positioning}
\usepackage[hidelinks]{hyperref}
\usepackage{orcidlink}
\usepackage{multicol}
\allowdisplaybreaks[2]
\newtheorem{theorem}{Theorem}
\newtheorem{lemma}{Lemma}[section]
\newtheorem{corollary}{Corollary}
\newcommand{\E}{\mathbb E}
\newcommand{\PP}{\mathbb P}
 
\newcommand{\Tr}{\operatorname{Tr}}
\newcommand{\Var}{\operatorname{Var}}

\newcommand{\ket}[1]{\lvert#1\rangle}
\newcommand{\bra}[1]{\langle#1\rvert}
\newcommand{\norm}[1]{\lVert#1\rVert}
\newcommand{\dd}{\mathrm d}

\newcommand{\run}[1]{\noindent\emph{#1.}\ }
\newcommand{\ip}[2]{\langle#1,#2\rangle}

\newcommand{\unif}{\operatorname{unif}}

\renewcommand{\thesection}{\Roman{section}}
\renewcommand{\thesubsection}{\thesection.\Alph{subsection}}

\makeatletter
\newcommand{\centeredheading}{\centering\let\@hangfrom\@firstofone}
\newcommand{\sectionfont}{\small\bfseries}
\renewcommand{\section}{\@startsection{section}{1}{\z@}  {-3.5ex \@plus -1ex \@minus -.2ex}{2.3ex \@plus .2ex}  {\normalfont\normalsize\sectionfont\centeredheading}}
\renewcommand{\subsection}{\@startsection{subsection}{2}{\z@}  {-2.6ex \@plus -.6ex \@minus -.2ex}{1.2ex \@plus .2ex}  {\normalfont\normalsize\centeredheading}}
\renewcommand{\subsubsection}{\@startsection{subsubsection}{3}{\z@}  {-2ex \@plus -.5ex \@minus -.2ex}{1ex \@plus .2ex}  {\normalfont\normalsize\itshape\raggedright}}
\newcommand{\heading@section}{\thesection.}
\newcommand{\heading@subsection}{\Alph{subsection}.}
\newcommand{\heading@subsubsection}{\arabic{subsubsection}.}
\renewcommand{\@seccntformat}[1]{\csname heading@#1\endcsname\enspace}
\makeatother
\begin{document}
\hypersetup{pdfauthor={Erfan Amidi},pdftitle={Symmetric Quantum Speedups Come in Even Powers, and One Quantum Query Has a Sharp Classical Cost}}
\newcommand{\Rna}{R_{\mathrm{na}}}
\newcommand{\Fam}{\mathcal G}
\newcommand{\GL}{\mathrm{GL}}
\newcommand{\Alt}{\mathrm{Alt}}
\newcommand{\Sym}{\mathrm{Sym}}
\newcommand{\one}{\mathbf 1}
\newcommand{\tv}{\mathrm{TV}}
\newcommand{\Id}{\mathrm{Id}}
\newcommand{\ind}{\mathbf 1}
\newcommand{\eps}{\varepsilon}
\newcommand{\abs}[1]{\lvert#1\rvert}
\newcommand{\FF}{\mathbb F}
\twocolumn[{\begin{@twocolumnfalse}
\begin{center}
{\LARGE\bfseries Symmetric Quantum Speedups Come in Even Powers,\\and One Quantum Query Has a Sharp Classical Cost\par}
\vspace{7pt}
{\large Erfan Amidi\,\orcidlink{0009-0007-2612-6313}\par}
\vspace{3pt}
{\small Institute for Advanced Studies in Basic Sciences\par}
\end{center}
\begin{abstract}
\setlength{\baselineskip}{11.4pt}
We study how the symmetries of a decision problem constrain the largest possible quantum speedup in query complexity. For invariant Boolean promise problems over arbitrary finite alphabets, we prove that every optimal uniform polynomial exponent relating randomized to quantum query complexity is an even integer \(2K\). A classical permutation inversion experiment determines \(K\), which is also the optimal exponent for eliminating classical adaptivity. We further determine the classical cost of a single quantum query without imposing symmetry. Among all Boolean promise problems on \(N\) bits solvable with one quantum query, the largest randomized query complexity is \(\Theta(\sqrt{N/\log N})\) with adaptive queries and \(\Theta(\sqrt N)\) with queries fixed in advance. Two batches attain the adaptive bound. We construct two transitive actions with identical cycle types and inversion scores. One admits constant-cost classical simulation of a single quantum query, while the other attains both maximal bounds.\par\vspace{-8.93662pt}
\end{abstract}
\vspace{8pt}
\end{@twocolumnfalse}}]
\section{Introduction}

A graph property may depend on how its edges meet, but it cannot depend on the names of its vertices. A symmetric property of a binary string depends only on the number of ones. In both cases, every input position is equivalent to every other. The difference lies in which relations among positions a symmetry preserves.
A classical query reads one symbol. A quantum query can act on a superposition of positions. The randomized cost is at most quadratic in the quantum cost under full permutation symmetry and at most quartic for graph properties~\cite{HLYZ}. These examples suggest a connection between the structure of a symmetry and the largest quantum speedup it permits.

Section~\ref{sec:power} establishes this connection through a classical experiment. A uniformly random symmetry permutes a table. Given an independently chosen uniform destination, an observer tries to recover its source by asking where individual entries went. The inversion score measures the gain over blind guessing.
Suppose one polynomial bounds randomized cost in terms of quantum cost for all invariant Boolean promise problems over a family of actions and all finite alphabets. We prove that the optimal exponent is an even integer \(2K\). The same \(K\) governs the growth of the supremum of the inversion score over the family and is the optimal exponent for replacing adaptive classical queries by a list fixed in advance (Appendix~\ref{ap:family}).
Even a single quantum query can solve problems whose classical cost grows with the input size. 

Section~\ref{sec:single} determines the largest such cost over all Boolean promise problems on \(N\) bits, without any symmetry assumption. The worst-case randomized query complexity is \(\Theta(\sqrt{N/\log N})\) with adaptive queries and \(\Theta(\sqrt N)\) with queries fixed in advance. Two batches suffice to attain the full benefit of adaptivity.

Section~\ref{sec:twins} connects the two results. We construct two transitive actions of the same group with identical cycle types and identical inversion scores at every query budget. Under one action, every invariant problem solvable with a single quantum query admits a constant-cost classical algorithm. Under the other, a single binary promise problem attains both extremal classical costs. Appendix~\ref{ap:one} proves the bounds and explains why inversion alone cannot predict the cost of one quantum query.

\subsection{Related work}\label{sub:related}

\run{Symmetry and polynomial speedups}
Ben-David and Podder~\cite{BDP} asked which symmetries preclude superpolynomial quantum speedups. Ben-David et al.~\cite{BD} answered this question for primitive actions. Under symmetry in both positions and symbols, Aaronson and Ambainis~\cite{AAstruct} proved \(R=O(Q^7\operatorname{polylog} Q)\). Chailloux~\cite{Chailloux} obtained \(R=O(Q^3)\) assuming only invariance under all position permutations.

Huang et al.~\cite{HLYZ} proved \(R=O(Q^2)\) for fully symmetric strings over finite alphabets, \(R=O(Q^4)\) for graph properties and \(R=O_k(Q^{2k})\) for \(k\)-uniform hypergraph properties in the adjacency model. \mbox{Theorem~\ref{th:even}} recovers these exponents with \(K=1,2,k\), respectively. Our proof combines Mar\'oti's theorem on primitive groups~\cite{Maroti,RS} with the permutation compression estimate of Huang et al.~\cite{HLYZ,CM}. Moving one block may affect many others. Our compatible lifts let us recover each address from a bounded number of forward images (Section~\ref{sub:sim}).

\run{One quantum query}
Aaronson and Ambainis~\cite{AA} studied Forrelation, originally called Fourier Checking. They gave a square-root simulation of one query and asked whether Forrelation needs \(\Omega(\sqrt N)\) queries or admits an \(O(\sqrt N/\log N)\) algorithm~\cite[Sec.~1.3]{AA}. Here \(N\) counts both tables. At smaller thresholds Bansal and Sinha~\cite{BS} proved an adaptive lower bound of \(\Omega(\sqrt{N/\log N})\). Sherstov, Storozhenko and Wu~\cite{SSW} proved related bounds for random orthogonal matrices.

Bogdanov et al.~\cite[Table~1, Theorem~4]{BCDL} proved a nonadaptive lower bound of \(\Omega(\sqrt N)\) for distinguishing Forrelation from uniform with constant bias and bounded the advantage of two-round distinguishers. Our two-batch upper bound holds pointwise for all one-query Boolean promises. Corollary~\ref{cor:AA} gives the intermediate order \(\Theta(\sqrt{N/\log N})\) at the usual Walsh thresholds. Up to a change in constant bias, bounded quadratic approximation characterizes one-query computability~\cite{AAIKS}. Our estimator uses both signs of a shared product to control variance. Only queries count.

\begin{figure}[!t]
\centering
\begingroup
\definecolor{probe}{HTML}{0072B2}\definecolor{target}{HTML}{08306B}\definecolor{context}{HTML}{7C8997}\definecolor{cellrule}{HTML}{B5C0CC}\begin{tikzpicture}[x=1mm,y=1mm,
  every node/.style={inner sep=0pt,font=\scriptsize},
  heading/.style={font=\footnotesize},
  vertex/.style={circle,draw=black!80,fill=white,minimum size=4.25mm,line width=.46pt},
  read/.style={draw=probe,line width=.82pt},
  >={Stealth[length=1.65mm,width=1.25mm]}]
  \node[heading] at (20.55,32) {\textbf{(a)} Inversion};
  \node[heading] at (64.55,32) {\textbf{(b)} Graph edges};
  \def\w{4.35}
  \foreach \row/\labeltext in {24/a,6/g(a)}{
    \node[anchor=east] at (5.55,\row) {\(\labeltext\)};
    \draw[cellrule,line width=.5pt] (6.3,\row-2.45) rectangle (41.1,\row+2.45);
    \foreach \i in {1,...,7}{
      \draw[cellrule,line width=.5pt] ({6.3+\i*\w},\row-2.45)--({6.3+\i*\w},\row+2.45);}
    \foreach \i in {1,...,8}{
      \node at ({6.3+(\i-.5)*\w},\row) {\(\i\)};}}
  \foreach \i/\j in {1/4,3/7,4/2,5/6,8/3}{
    \draw[context!65,densely dotted,line width=.43pt] ({6.3+(\i-.5)*\w},21.55)--({6.3+(\j-.5)*\w},8.45);}
  \foreach \i/\j in {2/5,6/1,7/8}{
    \draw[read,->] ({6.3+(\i-.5)*\w},21.55)--({6.3+(\j-.5)*\w},8.45);}
  \draw[target,line width=.85pt,fill=target!11] (15,3.55) rectangle (19.35,8.45);
  \node[target] at (17.175,6) {\(3\)};
  \draw[target,line width=.48pt] (17.175,3.55)--(17.175,2.1);
  \node[target] at (17.175,0.2) {\(y=3\)};
  \begin{scope}[xshift=45mm]
    \node[vertex] (u) at (9,17.1) {\(1\)};
    \node[vertex] (v) at (1.2,24) {\(2\)};
    \node[vertex] (w) at (16.8,24) {\(3\)};
    \draw[read] (u)--(v) (u)--(w);
    \node[vertex,draw=black!45,line width=1.05pt] (gu) at (22.5,8.2) {};
    \node[vertex] (gv) at (14.7,1.3) {};
    \node[vertex] (gw) at (30.3,1.3) {};
    \draw[read] (gv)--(gu) (gu)--(gw);
    \node[black!55] at (22.5,13.8) {\(g(1)\)};
    \node[probe] at (11.8,8.2) {\(g\{1,2\}\)};
    \node[probe] at (33.2,8.2) {\(g\{1,3\}\)};
  \end{scope}
  \draw[cellrule,line width=.35pt] (0,-3.9)--(41.1,-3.9) (44.55,-3.9)--(84.55,-3.9);
  \node at (20.55,-7.3) {Three point probes};
  \node at (20.55,-12.1) {\(g^{-1}(3)\in\{1,3,4,5,8\}\)};
  \node at (64.55,-7.3) {Intersect the two images};
  \node at (64.55,-12.1) {to locate \(g(1)\)};
\end{tikzpicture}\endgroup
\par\small\caption{Given \(y\), recover \(g^{-1}y\) for a hidden uniform permutation \(g\) of eight labels. (a) Three probes (blue) leave five candidates for \(y=3\). Dotted arrows show hidden images. (b) Removing the shared vertex \(g(1)\) from the two edge images leaves \(g\{2,3\}\).}\label{fig:inversion}
\end{figure}
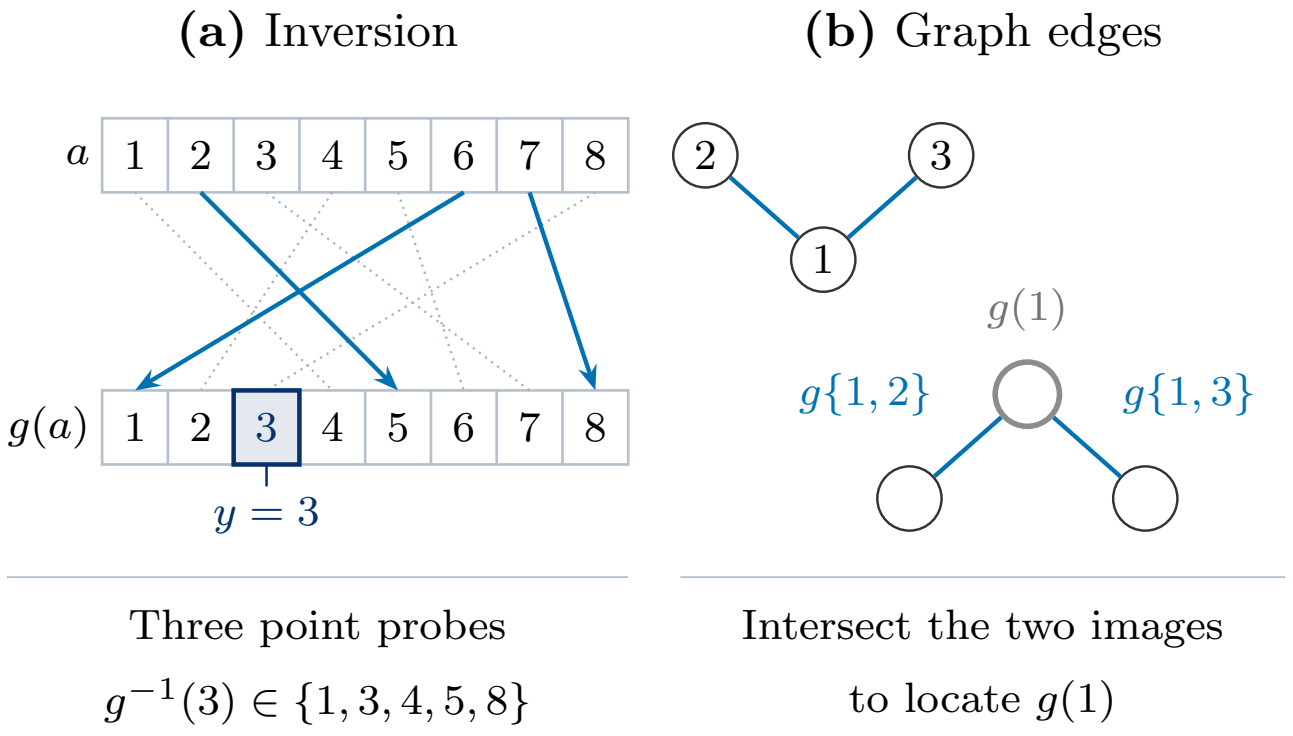

\run{Typical inputs and the worst case}
Turturean~\cite[Cor.~1.2]{Turturean} proved the Aaronson--Ambainis conjecture. On the uniform Boolean cube, a polynomial of degree at most \(d\) taking values in \([0,1]\) with variance at least \(\varepsilon>0\) has a variable of influence at least \((\varepsilon/d)^7\). By the Aaronson--Ambainis reduction~\cite{AAstruct}, classical algorithms can approximate acceptance probabilities on most inputs with polynomial query overhead. Our bounds cover every promised input. Theorems~\ref{th:even} and~\ref{th:inv} link the uniform exponent to inversion (Fig.~\ref{fig:inversion}). Theorem~\ref{th:one} gives the sharp one-query bound (Fig.~\ref{fig:twobatch}), and Theorem~\ref{th:twins} shows why inversion alone cannot predict it.

\section{The uniform power of a symmetry}\label{sec:power}
\subsection{Access and invariance}

Let \(G\le\Sym(X)\) act on \(n=|X|\ge1\) positions. A promise problem consists of a domain \(\mathcal D\subseteq\Sigma^X\) and a function \(f:\mathcal D\to\{0,1\}\). For every \(g\in G\) and \(x\in\mathcal D\) we require
\[
 (gx)_i=x_{g^{-1}i},\qquad gx\in\mathcal D,\qquad f(gx)=f(x).
\]
The alphabet is finite. A classical query returns \(x_i\). A quantum query acts on an address and a response register in the computational basis by
\[
 \ket{i}\ket{r}\longmapsto
 \ket{i}\ket{r\oplus\mathrm{enc}(x_i)} .
\]
An injective binary encoding is fixed and public. A whole symbol costs one query in either model. The oracle acts as the identity at a public dummy address. The worst-case numbers of queries at pointwise error at most \(1/3\) are \(Q\) for quantum and \(R\) for randomized algorithms. For \(\Rna\) the entire random query list precedes the first answer.

\begin{figure*}[!t]
\centering
\definecolor{bOne}{HTML}{0072B2}
\definecolor{soft}{HTML}{E8EEF4}
\definecolor{mute}{gray}{0.40}
\definecolor{grid}{gray}{0.80}
\tikzset{lab/.style={font=\footnotesize},tiny/.style={font=\scriptsize},
 gate/.style={draw,thick,fill=white,rounded corners=1.5pt,minimum height=7mm,
 minimum width=8mm,font=\footnotesize},>={Stealth[length=2.2mm]}}
\begin{tikzpicture}[x=1mm,y=1mm]
\begin{scope}
  \node[lab] at (26,42.5) {\textbf{(a)} One quantum query};
  \foreach \y/\name in {30/address $i$, 22/response, 14/work} {
    \draw[thick] (6,\y) -- (58,\y);
    \node[tiny,anchor=east] at (5,\y) {\name};
  }
  \node[gate,minimum height=22mm]          (prep) at (13,22) {$\ket\psi$};
  \node[gate,minimum height=14mm,fill=soft] (orc) at (29,26) {$O_b$};
  \node[gate,minimum height=22mm]          (fin)  at (45,22) {$E$};
  \node[tiny,anchor=south] at (55,30) {accept};
  \node[lab,align=center] at (29,3)
    {$P(x)=\dfrac nA\,F_U(z,z)=\dfrac{1}{A}z^{\mathsf T}Uz$};
  \node[tiny,mute] at (29,-5)
    {$A=N+1$,\quad $A\le n\le2A$,\quad $\|U\|\le1$};
\end{scope}
\begin{scope}[shift={(82,0)}]
  \node[lab] at (23,42.5) {\textbf{(b)} Two classical batches};
  \def\n{7}\def\s{2.6}\def\top{30}
  \foreach \ox/\tt in {0/{\textcolor{bOne}{\textbf{Batch 1}}\enspace row signs},
                       34/{\textcolor{mute}{\textbf{Batch 2}}\enspace column signs}}{
    \node[tiny,anchor=west] at ({\ox-4.6},{\top+6.4}) {\tt};
    \foreach \i in {1,...,\n}{\foreach \j in {1,...,\n}{
      \draw[grid,fill=white] ({\ox+(\j-1)*\s},{\top-\i*\s}) rectangle ++(\s,\s);}}
  }
  \foreach \i in {1,...,\n}{\draw[grid] (-4.6,{\top-\i*\s}) rectangle ++(\s,\s);}
  \foreach \i in {2,4,5}{
    \fill[bOne,opacity=.16] (0,{\top-\i*\s}) rectangle ({\n*\s},{\top-(\i-1)*\s});
    \draw[bOne,thick,fill=bOne!25] (-4.6,{\top-\i*\s}) rectangle ++(\s,\s);}
  \node[tiny,bOne] at (-3.3,{\top+1.6}) {$z_i$};
  \def\base{4.5}
  \foreach \j/\h in {1/1.3,2/4.0,3/0.7,4/3.4,5/1.0,6/2.6,7/0.9}{
    \fill[bOne!55] ({(\j-1)*\s+.4},\base) rectangle ++({\s-.8},\h);}
  \draw (0,\base) -- ({\n*\s},\base);
  \node[tiny,bOne,anchor=north] at ({\n*\s/2},{\base-.6}) {weights $|D_j|$};
  \foreach \j/\h in {1/1.3,2/4.0,3/0.7,4/3.4,5/1.0,6/2.6,7/0.9}{
    \fill[bOne!20] ({34+(\j-1)*\s+.4},\base) rectangle ++({\s-.8},\h);}
  \draw (34,\base) -- ({34+\n*\s},\base);
  \foreach \j in {2,4,6}{
    \fill[mute,opacity=.18] ({34+(\j-1)*\s},{\top-\n*\s}) rectangle ++(\s,{\n*\s});
    \draw[mute,thick,fill=mute!25] ({34+(\j-1)*\s},{\top+.2}) rectangle ++(\s,\s);}
  \node[tiny,mute,anchor=east] at (33.4,{\top+.2+\s/2}) {$z_j$};
  \node[tiny,mute,anchor=north] at ({34+\n*\s/2},{\base-.6}) {sample by weight};
\end{scope}
\end{tikzpicture}
\par\small\caption{Simulating one quantum query. (a)~For input bits \(b_i\) with signs \(x_i=(-1)^{b_i}\), the oracle \(O_b\) acts on the prepared state \(\ket\psi\). The measurement effect \(E\) gives the acceptance probability \(P(x)\).
(b)~Lemma~\ref{lem:reduce} represents \(P(x)\) using a known \(n\times n\) contraction \(U\) and a vector \(z\) of repeated signs and constants. Both grids show \(U\). Row answers (blue) give the weights \(|D_j|\) for sampling columns (gray) in Lemma~\ref{lem:bilinear}.}\label{fig:twobatch}
\end{figure*}
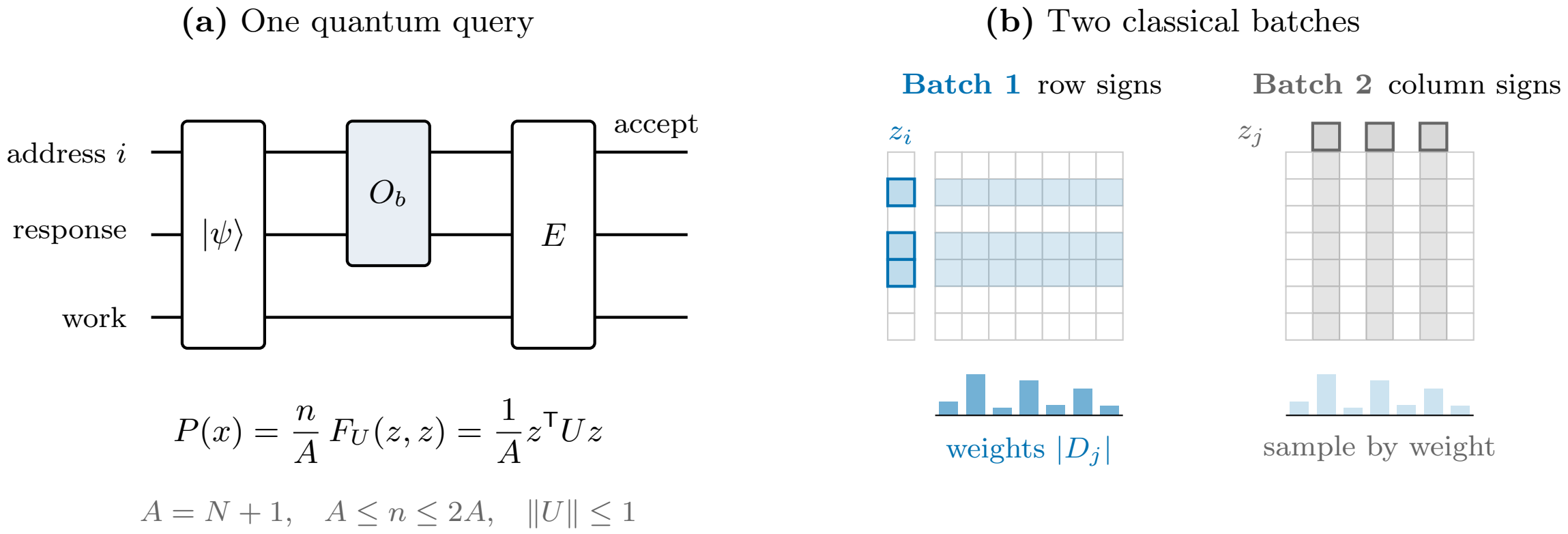

Fix a nonempty family \(\Fam\) of actions. For query costs \(A,B\), define
\[
 [B:A]_s=\inf\{d\ge0:1+B\le C(1+A)^d\},
\]
where one finite \(C\) must work for every invariant problem on every action in \(\Fam\). For \(s=2\) the inputs are binary. For \(s=*\) the same \(C\) covers all finite alphabets. Set \(\inf\varnothing=\infty\) and write
\[
 d_s=[R:Q]_s,\quad a_s=[\Rna:R]_s,\quad b_s=[\Rna:Q]_s.
\]
Let \(K\) count the letters on a chain at levels that grow together, as in \eqref{eq:K}. Set \(K=\infty\) if the uniform bounds of Section~\ref{sub:chain} fail.
\begin{theorem}[Even powers]\label{th:even}
For every family of finite position actions,
\[
 d_*=b_*=b_2=2K,\qquad K\in\{0,1,2,\ldots,\infty\}.
\]
Every finite power displayed here is attained as a uniform upper bound.
\end{theorem}

A smaller power fails on some sequence, which may depend on the power. The adaptive lower bound allows growing alphabets. On bits, the sharp power \(b_2\) concerns fixed lists.

\subsection{A classical experiment}

Draw \(g\) uniformly from \(G\) and \(y\) independently and uniformly from \(X\). The observer knows \(y\), can read at most \(t\) values \(g(a)\) adaptively and must return \(g^{-1}y\). Define
\begin{equation}\label{eq:inv}
 I_X(t)=n\max_{\mathcal A}\PP\{\mathcal A^g(y)=g^{-1}y\}.
\end{equation}
The score in \eqref{eq:inv} gives one for blind guessing and \(n\) for perfect recovery. At zero queries, knowing the orbit of \(y\) gives one unit per orbit. Write \(\kappa\) for the least growth power in the infimum sense,
\[
 \kappa=\inf\{k\ge0:\sup_{X\in\Fam}I_X(t)=O((1+t)^k)\}.
\]
Here and below the notation \(X\in\Fam\) includes its specified group action.

\begin{theorem}[Inversion and adaptivity]\label{th:inv}
The exponent parameter in Theorem~\ref{th:even} satisfies
\[
 K=\kappa=a_2=a_* .
\]
For finite \(K\), \(\sup_{X\in\Fam} I_X(t)=\Theta((1+t)^K)\).
\end{theorem}
For \(1\le K<\infty\), composing the bounds with arbitrarily small exponent slack gives \(b_2\le a_2d_2\), hence \(2\le d_2\le2K\).
For the full symmetric group acting on \(a\)-subsets, \(K=a\) for fixed \(a\) and growing ground sets. A list of \(t\) probes names at most \(at\) letters. The stabilizer freely permutes the rest. Conversely, \(O(t)\) probes can identify \(t\) letters and distinguish all their \(a\)-subsets (Section~\ref{sub:inv}).

For graph edges, \(K=2\) and the uniform quantum power is four. Figure~\ref{fig:inversion} shows the same permutation on points and on edges. Intersecting two images reveals the common vertex. Each further incident edge then identifies its other endpoint. Thus \(t\ge2\) distinct probes sharing a vertex determine all \(\binom{t+1}{2}\) edge images on those vertices.

More generally, refine each orbit into invariant blocks. In the finite-power regime each growing primitive level has \(\ell\) axes of \(a\)-subsets and contributes \(a\ell\) letters. Only levels that grow together along one path count together.

\section{The cost of one quantum query}\label{sec:single}

We now drop the symmetry assumption.

\begin{theorem}[Single quantum query]\label{th:one}
For partial Boolean functions on \(N\) bits,
\begin{gather*}
 \max_{Q(f)\le1} R(f)=\Theta\bigl(\sqrt{N/\log N}\bigr),\\
 \max_{Q(f)\le1} \Rna(f)=\Theta(\sqrt N).
\end{gather*}
Two classical batches attain the first upper bound. A single family of promises attains both lower orders.
\end{theorem}

The simulation in Fig.~\ref{fig:twobatch} reduces one query to a bilinear form. Lemma~\ref{lem:reduce} gives a known real contraction \(U\) of order \(n\) and a length-\(n\) vector \(z\) of repeated input signs and constants. Estimating \(F_U(z,z)=z^{\mathsf T}Uz/n\) suffices. Our fixed list samples rows and columns independently.

The first batch in Lemma~\ref{lem:bilinear} uses one row sample to screen columns and another, independent sample to assign signed weights \(D_j\) to those retained. The second batch samples columns with replacement in proportion to \(|D_j|\). A rescaled average of \(\operatorname{sgn}(D_j)z_j\) estimates the form. If all weights vanish, the estimate is zero.

\setcounter{topnumber}{1}
\begin{figure}[t]
\centering
\definecolor{bOne}{HTML}{0072B2}
\definecolor{soft}{HTML}{E8EEF4}
\definecolor{mute}{gray}{0.40}
\definecolor{grid}{gray}{0.80}
\tikzset{lab/.style={font=\footnotesize},tiny/.style={font=\scriptsize},
 gate/.style={draw,thick,fill=white,rounded corners=1.5pt,minimum height=7mm,
 minimum width=8mm,font=\footnotesize},>={Stealth[length=2.2mm]}}
\begin{tikzpicture}[x=1mm,y=1mm]
  \draw[->,thick] (0,0) -- (75,0) node[right,tiny]{reads};
  \foreach \x/\t in {12/{\sqrt N/\log N}, 40/{\sqrt{N/\log N}}, 68/{\sqrt N}}{
    \draw[thick] (\x,-1.2) -- (\x,1.2);
    \node[lab,below=1.2mm] at (\x,0) {$\t$};}
  \draw[decorate,decoration={brace,amplitude=2mm},thick,mute] (12,3) -- (68,3)
    node[midway,above=2.4mm,tiny,mute,align=center]
    {Forrelation bounds of Aaronson and Ambainis~\cite{AA}};
  \fill[bOne]     (40,0) circle (1.3);
  \fill[black!70] (68,0) circle (1.3);
  \node[tiny,bOne,align=center]     at (40,-11.5) {two batches\\(adaptive)};
  \node[tiny,black!70,align=center] at (68,-11.5) {fixed list\\(nonadaptive)};
\end{tikzpicture}
\par\medskip
{\footnotesize
\setlength{\tabcolsep}{4pt}\renewcommand{\arraystretch}{1.14}
\begin{tabular*}{\columnwidth}{@{\extracolsep{\fill}}lll@{}}
\hline
Classical reads & Earlier bounds & Corollary~\ref{cor:AA}\\
\hline
Fixed list, \(\Rna\) & \(O(\sqrt N)\)~\cite{AA} & \(\Theta(\sqrt N)\)\\
 & \(\Omega(\sqrt N)\)~\cite{BCDL} &\\
Adaptive, \(R\) & \(O(\sqrt N)\)~\cite{AA} & \(\Theta(\sqrt{N/\log N})\)\\
 & \(\Omega(\sqrt N/\log N)\)~\cite{AA} &\\
\hline
\end{tabular*}\par}
\vspace{6.91pt}
\parbox{\columnwidth}{\scriptsize At the smaller thresholds \(2^{-10}\) and \(2^{-11}\), Bansal and Sinha~\cite{BS} proved the adaptive lower bound \(\Omega(\sqrt{N/\log N})\).}
\par\small\caption{Walsh Forrelation at the thresholds of Corollary~\ref{cor:AA}. The adaptive order is the geometric mean of the two earlier bounds, shown on a logarithmic scale.}\label{fig:landscape}
\end{figure}

\begin{figure}[t]
\centering
\definecolor{bOne}{HTML}{0072B2}
\definecolor{soft}{HTML}{E8EEF4}
\definecolor{mute}{gray}{0.40}
\definecolor{grid}{gray}{0.80}
\tikzset{lab/.style={font=\footnotesize},tiny/.style={font=\scriptsize},
 gate/.style={draw,thick,fill=white,rounded corners=1.5pt,minimum height=7mm,
 minimum width=8mm,font=\footnotesize},>={Stealth[length=2.2mm]}}
\begin{tikzpicture}[x=1mm,y=1mm]
  \def\c{4}
  \newcommand{\block}[2]{\foreach \i in {0,...,3}{\foreach \j in {0,...,3}{
      \draw[grid] ({#1+\j*\c},{6+\i*\c}) rectangle ++(\c,\c);}}
    \draw[thick] (#1,6) rectangle ++({4*\c},{4*\c});
    \node[lab] at ({#1+2*\c},3.6) {#2};}
  \node[lab,anchor=west] at (-1,35.75) {\textbf{(a)} $X_+$};
  \block{0}{$\mathsf V\times \mathsf V$}
  \block{21}{$\mathsf V\times \mathsf V$}
  \draw[<->,thick,mute] (8,28.5) to[bend left=35]
    node[midway,above,lab]{$C_2$} (29,28.5);
  \node[lab,align=center] at (18.5,-5)
    {\textcolor{black!70}{all invariant promises}\\[2pt]$\Rna=O(2^{4Q})$};
\begin{scope}[shift={(45,0)}]
  \node[lab,anchor=west] at (-1,35.75) {\textbf{(b)} $X_-$};
  \block{0}{$\mathsf V\times \mathsf L$}
  \block{21}{$\mathsf L\times \mathsf V$}
  \draw[<->,thick,mute] (8,28.5) to[bend left=35]
    node[midway,above,lab]{$C_2$} (29,28.5);
  \draw[bOne,very thick,fill=bOne!25] ({1*\c},{6+2*\c}) rectangle ++(\c,\c);
  \draw[bOne,very thick,fill=bOne!25] ({21+2*\c},{6+1*\c}) rectangle ++(\c,\c);
  \draw[bOne,thick] ({1.5*\c},{6+2.5*\c}) to[bend right=25] ({21+2.5*\c},{6+1.5*\c});
  \node[lab,bOne,fill=white,inner sep=.65pt] at ({1.5*\c},24.65)       {$(u,\beta)$};
  \node[lab,bOne,fill=white,inner sep=.65pt] at ({21+2.5*\c},24.65)   {$(\alpha,v)$};
  \node[lab,align=center] at (18.5,-5)
    {\textcolor{bOne}{one binary promise}\\[2pt]$Q=1$, $R=\Theta\bigl(\sqrt{N/\log N}\bigr)$};
\end{scope}
  \draw[black] (-2.075,-12.945) -- (84.075,-12.945);
  \node[tiny,align=center,inner xsep=0pt,inner ysep=0pt] at (41,-17.833)
    {same group $H=(\mathrm{GL}(V)\times\mathrm{GL}(V))\rtimes C_2$, same cycle types,\\[-1pt]
     same inversion scores $I_{X_\pm}(t)=2\min\{2^t,2^m-1\}^2$ for $t\ge1$};
\end{tikzpicture}
\par\small\caption{Each \(X_\pm\) has \(N=2(2^m-1)^2\) positions. For \(V=\FF_2^m\), take nonzero vectors \mbox{\(u,v\in\mathsf V\)} and nonzero linear forms \mbox{\(\alpha,\beta\in\mathsf L\)}. \(C_2\) swaps blocks and coordinates. Blue cells in the schematic grids index one entry of \(T\) in \eqref{eq:F}. For sufficiently large \(m\), (b) attains both displayed costs and \(\Rna=\Theta(\sqrt N)\).}\label{fig:twins}
\end{figure}

The upper bounds hold on every promised input. For the lower bounds, let \(T\) be real orthogonal of order \(D\) with entries of size \(O(D^{-1/2})\). For sign tables \(x,y\) of length \(D\), put
\begin{equation}\label{eq:F}
 F_T(x,y)=D^{-1}x^{\mathsf T}Ty .
\end{equation}
The one-query measurement on the concatenated tables in Lemma~\ref{lem:flat} gives
\[
 \PP(+)=\tfrac12(1+F_T(x,y)).
\]
The \emph{signed promise} asks for \(\one_{\{F_T>0\}}\) given \(|F_T|\ge1/2\). Reporting one on \(+\) succeeds with probability \((1+|F_T|)/2\ge3/4\). Both classical orders hold for every such sequence, including normalized Walsh matrices.

\begin{corollary}\label{cor:AA}
For the usual two-table Walsh promise \(F_T\ge3/5\) versus \(|F_T|\le1/100\), the two classical costs have the orders in Theorem~\ref{th:one}, with \(N=2D\).
\end{corollary}
At these thresholds two batches save a factor of order \(\sqrt{\log N}\) over a fixed list (Fig.~\ref{fig:landscape}).

The corollary compares classical costs. The one-query witness uses the signed promise.

The key to the upper bound is how the first batch assigns weights. Each \(D_j\) is half the difference of two nonnegative products built from the same row answers. Sharing these answers controls the variance (Lemma~\ref{lem:bilinear}). For the lower bound, Section~\ref{sub:gauss} limits how well adaptive queries distinguish the Gaussian laws that generate the signs.

\section{Two actions with identical inversion curves}\label{sec:twins}

For \(V=\FF_2^m\) put \(\mathsf V=V\setminus\{0\}\) and \(\mathsf L=V^*\setminus\{0\}\), where \(V^*\) is the dual. The group
\[
 H=(\GL(V)\times\GL(V))\rtimes C_2
\]
acts on two sets of size \(N=2(2^m-1)^2\), with blocks tagged \(0,1\) in order,
\[
 \begin{aligned}
 X_+&=(\mathsf V\times \mathsf V)\sqcup(\mathsf V\times \mathsf V),\\
 X_-&=(\mathsf V\times \mathsf L)\sqcup(\mathsf L\times \mathsf V).
 \end{aligned}
\]
Each factor acts on its coordinate by \(u\mapsto Au\) on vectors and by \(\alpha\mapsto A^{-\mathsf T}\alpha\) on forms. The generator of \(C_2\) sends \((h,p,q)\) to \((1-h,q,p)\) and swaps the factors by conjugation.

\pagebreak
\onecolumn
\begingroup
\setlength{\multicolsep}{0pt}
\begin{multicols}{2}
\begin{theorem}[Matched transitive actions]\label{th:twins}
For \(m\ge2\) both actions are transitive. Every element has the same cycle type on both sets. Their inversion scores coincide and equal
\[
 I_{X_\pm}(t)=
 \begin{cases}
 1,&t=0,\\
 2\min\{2^t,2^m-1\}^2,&t\ge1.
 \end{cases}
\]
On \(X_+\) the bound \(\Rna=O(2^{4Q})\) holds for every invariant promise over any finite alphabet. On \(X_-\), for all sufficiently large \(m\), an invariant binary promise with \(Q=1\) attains both lower orders of Theorem~\ref{th:one}.
\end{theorem}

Figure~\ref{fig:twins} shows what the inversion score misses. A linear form \(\alpha\in\mathsf L\) maps a vector \(u\in\mathsf V\) to the bit \(\alpha(u)\). On \(X_-\), the positions \((u,\beta)\) and \((\alpha,v)\) yield \(\alpha(u)\) and \(\beta(v)\). Together they give the sign \mbox{\((-1)^{\alpha(u)+\beta(v)}\)}. Correcting the constant direction in each factor gives the orthogonal matrix in \eqref{eq:F} (Section~\ref{sub:pairing}). On \(X_+\), sampling a low-dimensional subspace in each coordinate suffices to simulate any fixed number of quantum queries (Section~\ref{sub:rank}).

\setcounter{topnumber}{2}
\section{Discussion}

The inversion experiment answers a uniform question about families. For either action in Theorem~\ref{th:twins}, taking the supremum over dimensions gives \(2\cdot 4^t\) for \(t\ge1\). Both families therefore have infinite uniform power. Their different behavior at a single query shows exactly what is lost by passing to that power. Even retaining the entire inversion curve and the permutation character leaves this distinction unresolved.

A remaining objective is to characterize, from the action alone, the largest classical cost at each prescribed quantum budget. Theorems~\ref{th:one} and~\ref{th:twins} settle the unrestricted binary endpoint and separate two actions there. They leave the corresponding finite-budget classification open. All comparisons charge access to the input. They imply no running-time separation for unrestricted computation.

\section*{AUTHOR CONTRIBUTIONS}

The author conceived the framework, developed and proved the results, and wrote the manuscript. The author personally verified every definition, statement and proof. Large language model assistants were used for literature search and copy-editing, and as an independent check of algebraic manipulations, numerical evaluations and proof steps.

\end{multicols}

\section*{\refname}
\begin{multicols}{2}
\def\section*#1{}
\raggedcolumns
\newcommand{\arx}[1]{\href{https://arxiv.org/abs/#1}{arXiv:#1}}

\end{multicols}
\endgroup

\twocolumn
\appendix
\renewcommand{\thesection}{\Alph{section}}
\renewcommand{\thesubsection}{\thesection.\arabic{subsection}}
\makeatletter
\renewcommand{\heading@section}{Appendix \thesection.}
\renewcommand{\heading@subsection}{\arabic{subsection}.}
\makeatother
\numberwithin{equation}{section}
\numberwithin{figure}{section}
\usetikzlibrary{arrows.meta}
\makeatletter
\newenvironment{proofmap}{ \par\vspace{14pt plus 12pt}\noindent\begin{minipage}{\columnwidth} \def\@captype{figure} \setlength{\abovecaptionskip}{15pt} \centering
\definecolor{ink}{HTML}{102D47}\definecolor{cobalt}{HTML}{125BA4}\definecolor{deep}{HTML}{08365F}\definecolor{river}{HTML}{477AAB}\definecolor{lineblue}{HTML}{A1BFD6}\definecolor{tint}{HTML}{EFF6FC}\tikzset{ proofmap/.style={x=1pt,y=-1pt, every node/.style={font=\footnotesize,align=center,    text=ink,inner sep=0pt,outer sep=0pt}}, card/.style={fill=tint,draw=lineblue,rounded corners=2pt,line width=.55pt,    minimum width=113pt,minimum height=39pt}, finish/.style={fill=white,text=ink,draw=lineblue,line width=.55pt,rounded corners=2pt,    minimum width=242pt,minimum height=52pt}, wire/.style={draw=river,line width=.65pt,rounded corners=2pt}, go/.style={wire,-{Stealth[length=4.2pt,width=3.8pt]},shorten >=1pt}, mini/.style={font=\scriptsize,text=cobalt,fill=white,inner sep=1.5pt}, banner/.style={font=\small,text=deep,anchor=west}} \newcommand{\lid}[1]{{\color{cobalt}\scshape Lemma~##1}}}{ \end{minipage}\par\medskip
}
\makeatother

\setlength{\abovedisplayskip}{9.5pt plus 2pt minus 4pt}
\setlength{\belowdisplayskip}{9.5pt plus 2pt minus 4pt}
\section{The uniform power of a family}\label{ap:family}

We prove Theorems~\ref{th:even} and~\ref{th:inv} by counting the letters needed to specify a position along a chain of blocks. This count bounds the length of our fixed query list and determines how the inversion score grows. Binary and tagged inputs show that the query exponents are sharp (Fig.~\ref{fig:family-map}).

\begin{proofmap}
\begin{tikzpicture}[proofmap]
\node[banner,anchor=center] at (56.5,8) {Simulation};
\node[banner,anchor=center] at (185.5,8) {Witnesses};
\draw[lineblue] (0,22)--(113,22) (129,22)--(242,22);
\node[card] (a1) at (56.5,54) {\lid{\ref{lem:marks}}\\[3pt]The letters of a child};
\node[card,minimum height=48pt] (a2) at (56.5,116) {\lid{\ref{lem:lift}}\\[3pt]A lift that preserves\\fixed points};
\node[card,minimum height=48pt] (a3) at (56.5,182) {\lid{\ref{lem:table}}\\[3pt]The value of a lift\\at one address};
\node[card,minimum height=62pt] (a4) at (56.5,255)
 {\lid{\ref{lem:sim}}\\[3pt]One fixed list\\of queries\\[4pt]\(b_*\le 2K,\quad a_*\le K\)};
\node[card,minimum height=62pt] (a5) at (56.5,335)
 {\lid{\ref{lem:inv}}\\[3pt]The growth of the\\inversion score\\[4pt]\(\kappa=K\)};
\draw[go] (a1)--(a2);
\draw[go] (a2)--(a3);
\draw[go] (a3)--(a4);
\draw[go] (a4)--(a5);
\node[card,minimum width=92pt,fill=white] (chain) at (185.5,54) {Eq.~\eqref{eq:retained}\\[3pt]Retained chain};
\node[card,minimum width=100pt,minimum height=68pt] (a6) at (185.5,134)
 {\lid{\ref{lem:binary}}\\[3pt]One binary promise\\for two bounds\\[5pt]\(b_2\ge 2K,\ a_2\ge K\)};
\node[card,minimum width=100pt,minimum height=68pt] (a7) at (185.5,230)
 {\lid{\ref{lem:tag}}\\[3pt]A lower bound\\from tagged inputs\\[5pt]\(d_*\ge 2K\)};
\draw[go] (chain)--(a6);
\draw[go] (chain.west)--(123,54)--(123,230)--(a7.west);
\draw[go] (a6.east)--(241,134)--(241,279)--(226,279)--(226,294);
\draw[go] (a7.south)--(185.5,294);
\node[card,minimum height=72pt] (a8) at (185.5,330)
 {\lid{\ref{lem:infinite}}\\[4pt]When no finite\\power suffices\\[5pt]\(\kappa=a_2=d_*=\infty\)};
\draw[lineblue] (0,383)--(242,383);
\node[mini] at (121,383) {Combining the finite and infinite cases};
\node[finish,minimum height=76pt] at (121,439)
  {Theorem~\ref{th:even}\quad Even powers\\[3pt]\(d_*=b_*=b_2=2K\)\\[7pt]
   Theorem~\ref{th:inv}\quad Inversion and adaptivity\\[3pt]\(\kappa=a_2=a_*=K\)};
\end{tikzpicture}
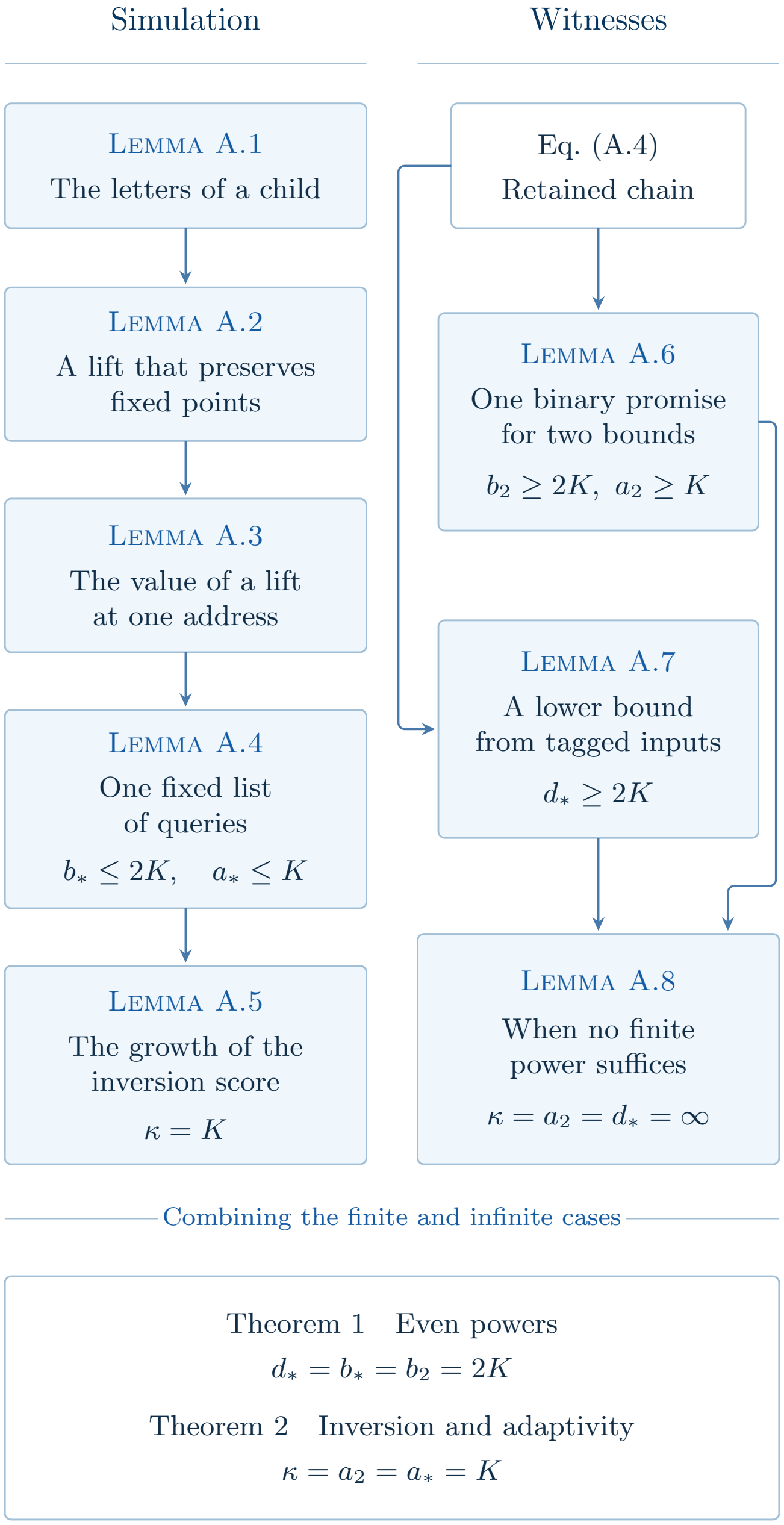
\par\small\caption{Proof dependencies for Theorems~\ref{th:even} and~\ref{th:inv}. For \(1\le K<\infty\), the two witnesses give matching lower bounds. Lemma~\ref{lem:infinite} reuses their methods when a uniform bound fails.}\label{fig:family-map}
\end{proofmap}

\subsection{Counting letters along a chain}\label{sub:chain}

Fix an orbit \(O\). Refine it by a maximal chain of \(G\)-invariant partitions,
\[
 \{O\}=\mathcal P_0\prec\mathcal P_1\prec\cdots
       \prec\mathcal P_h=\{\{x\}:x\in O\}.
\]
The children of \(P\in\mathcal P_{j-1}\) are the blocks of \(\mathcal P_j\) inside \(P\). Denote their set by \(\mathcal C(P)\) and the setwise stabilizer of \(P\) by \(G_{\{P\}}\). Its image
\[
 H_P=G_{\{P\}}\big|_{\mathcal C(P)}
\]
is transitive. Any intermediate partition preserved by \(H_P\) transports to all translates of \(P\), contradicting maximality. Thus \(H_P\) is primitive.

Choose a reference parent \(P_*\) at each level and maps \(\tau_P\in G\) carrying \(P_*\) to \(P\). The coordinates at different parents then agree in the following sense,
\begin{equation}\label{eq:transport}
 gP=P'\quad\Longrightarrow\quad
 \tau_{P'}^{-1}g\tau_P\in G_{\{P_*\}} .
\end{equation}
In particular the induced map on the reference children belongs to \(H_{P_*}\).

Suppose first that some \(s,h_0,c,\eta>0\) work for every maximal chain on every orbit in the family, with
\[
 |X/G|\le s,\qquad h\le h_0,\qquad \log|H_P|\ge c b^\eta ,
\]
where \(b=|\mathcal C(P)|\). We treat failure of these bounds in Section~\ref{sub:infinite}.

\run{Primitive levels}
For large degrees we use Mar\'oti's theorem \cite{Maroti,RS}. Write \(H=H_{P_*}\) and identify each child with an ordered tuple of subsets,
\begin{equation}\label{eq:product}
 \begin{gathered}
 \Alt(m)^\ell\le H\le\Sym(m)\wr\Sym(\ell),\\
 (S_1,\ldots,S_\ell)\in\binom{[m]}a^{\!\ell},
 \qquad 1\le a\le m/2 .
 \end{gathered}
\end{equation}
The Mathieu exceptions have bounded degree. The alternative order bound in \cite[Theorem 2.3]{RS} has logarithm \(O((\log b)^2)\), smaller than \(cb^\eta\) for large \(b\).

Each child uses \(r=a\ell\) letters. Since \(a\le m/2\),
\[
 b^{1/r}=\binom ma^{1/a}
 =\left(\prod_{i=0}^{a-1}\frac{m-i}{a-i}\right)^{1/a}
 \ge \frac ma\ge 2 .
\]
Thus \(r\le\log_2 b\). The group in \eqref{eq:product} acts faithfully on \(m\ell\) tagged letters. As \(m,\ell\le b\),
\[
 \begin{aligned}
 cb^\eta&\le\log|H|\le m\ell\log(m\ell)\\
 &\le 2(m/a)\,r\log b .
 \end{aligned}
\]
Hence
\[
 b^{1/r}\ge\frac ma
 \ge\frac{cb^\eta}{2\log_2 b\log b}.
\]
Taking logs gives \(1/r\ge\eta-o(1)\). Since \(r\) is integral, \mbox{\(a\ell\le\lfloor1/\eta\rfloor\)} for large \(b\). Including bounded degrees gives \(a\le A\) and \(\ell\le L_0\) uniformly.

\run{Simultaneous growth}
Fix one description per permutation isomorphism class, also using it for the same action pulled back from a quotient. For a chain \(\mathcal C\), count only product levels of width exceeding \(M\),
\begin{equation}\label{eq:K}
 \begin{aligned}
 k_M(\mathcal C)&=\sum_{j:\,m_j>M}a_j\ell_j,\\
 K&=\lim_{M\to\infty}\sup_{\mathcal C}k_M(\mathcal C).
 \end{aligned}
\end{equation}
The supremum runs over all maximal chains on all orbits in the family. For \(D=h_0 A L_0\), taking integral upper bounds, we have
\[
 0\le \sup_{\mathcal C} k_{M+1}(\mathcal C)
   \le \sup_{\mathcal C} k_M(\mathcal C)\le D .
\]
This integer sequence stabilizes. Consequently, for every large \(L\) one chain satisfies
\begin{equation}\label{eq:retained}
 \sum_{j:\,m_j>L^4}a_j\ell_j=K .
\end{equation}
The same chain supplies all the summands. When \(K=0\) every degree is bounded. The orbit and height bounds then bound \(|X|\).

\subsection{Coordinates compatible with the group}

A local coordinate permutation need not act independently of the other blocks. We therefore pass to quotients by actual normal subgroups of the acting group.

Starting at \((X_0,G_0)=(X,G)\), choose a minimal nontrivial normal subgroup \(N_j\) of each nontrivial \(G_j\). Put
\[
 X_{j+1}=X_j/N_j,\quad
 G_{j+1}=\operatorname{im}\big(G_j\to\Sym(X_{j+1})\big).
\]
A fiber of \(X_j\to X_{j+1}\) is one \(N_j\)-orbit. Its points will be called children of the corresponding quotient point. The kernel of the group map may strictly contain \(N_j\).

Every passage strictly coarsens the partition on at least one original orbit. The number \(e\) of passages thus satisfies
\[
 e\le\sum_{O\in X/G} h_0\le sh_0 .
\]
We write \(N\) for the group of the current layer and \(N_x\) for its point stabilizer.

\begin{lemma}[The letters of a child]\label{lem:marks}
There is a uniform \(B\) such that either all fibers in a layer have size at most \(B\), or
\[
 N=\prod_{i=1}^r\Alt(\Omega_i),\qquad |\Omega_i|=m>2D+7 .
\]
In the latter case each child \(x\) has canonical sets \(S_i(x)\subset\Omega_i\) of marked letters. Put
\[
 \begin{gathered}
 d(x)=\sum_i |S_i(x)|\le D,\quad
 U(S)=\prod_i\Alt(\Omega_i\setminus S_i),\\
 V(S)=\prod_i\Alt(\Omega_i)_{\{S_i\}} .
 \end{gathered}
\]
Here \(U(S)\) fixes the marks individually and \(V(S)\) preserves each set. For \(S=S(x)\),
\begin{equation}\label{eq:marks}
 U(S)\le N_x\le V(S).
\end{equation}
Group elements transport the marks by bijections of the tagged letters. For a fixed cutoff \(M_0\), chosen sufficiently large, every original position has
\[
 \sum_{j:\,m_j>M_0}d(x_j)\le K,
\]
where \(x_j\) denotes its projection at layer \(j\).
\end{lemma}

\begin{proof}
\emph{The normal image.}
At a product level \eqref{eq:product} of width \(t>2A+7\), put
\[
 S_0=\Alt(t)^\ell,\qquad
 [H:S_0]\le 2^{L_0}L_0! .
\]
Every normal subgroup of \(S_0\) is a product of factors. Indeed, commuting with any factor on which the projection is nontrivial gives that entire simple factor. Primitivity makes \(H\) transitive on the axes, since agreement on a proper orbit of axes would define a block system. Thus for \(J\unlhd H\),
\[
 J\cap S_0\in\{1,S_0\},\qquad
 [J,S_0]\le J\cap S_0 .
\]
The centralizer \(C_H(S_0)\) is trivial. Its elements fix each axis and commute with every three-cycle there, hence fix every letter. Consequently \(J\ne1\) implies \(J\ge S_0\).

\run{A common width}
Write \(N=T^r\) with \(T\) simple \cite{DM}. Call a level large if it has product width \(t\ge u\), where \(u>2A+7\) and \(|\Alt(u)|>D!\). Bound all other degrees by \(b_0\). Choose \(v>2D+u+7\) with
\[
 |\Alt(v-D)|>\max\{b_0!,2^{L_0}L_0!,D!\}.
\]
Refine the \(N\)-orbit partition to points by a maximal chain of \(G_j\)-invariant partitions. At each parent \(P\) in a fiber put
\[
 J_P=N\cap(G_j)_{\{P\}},\qquad
 \rho_P:J_P\longrightarrow H_P .
\]
The image on the children is normal since \(N\unlhd G_j\), and transitive since any element of \(N\) carrying a point of \(P\) into \(P\) stabilizes \(P\).

Put \(B=\max\{b_0,v^{AL_0}\}^{h_0}\). If \(|F|>B\), some level has width \(t\ge v\). Otherwise each branching number is at most \(B^{1/h_0}\), contradicting the height bound.

At this level \(\rho_P(J_P)\) contains \(S_0\). Pulling back one axis gives
\[
 L\le T^r,\qquad \phi:L\twoheadrightarrow\Alt(t).
\]
Let \(L^{[i]}\) be the kernel of projection onto the first \(i\) coordinates. Then
\[
 L=L^{[0]}\ \unrhd L^{[1]}\unrhd\cdots\unrhd L^{[r]}=1 .
\]
Each \(\phi(L^{[i]})\) is normal in the simple group \(\Alt(t)\). Take the least \(i\) with trivial image. The preceding image is the full group, so
\[
 \Alt(t)\ \twoheadleftarrow\
 L^{[i-1]}/L^{[i]}\simeq\operatorname{pr}_i(L^{[i-1]})\le T .
\]
In particular \(|T|\ge|\Alt(t)|>b_0!\).

At the root \(J_F=N\), and some factor acts faithfully on the children. The root is therefore large. Write \(S_F=\Alt(m)^{\ell'}\). Since
\[
 |H_F/S_F|\le 2^{L_0}L_0!<|T|,
\]
every factor maps trivially to the quotient. The normal image argument now gives
\[
 S_F\le\rho_F(N)\le S_F .
\]
Each nontrivial factor image is a simple normal subgroup of \(S_F\), hence one axis. Thus \(T\simeq\Alt(m)\) and \(m\ge t\ge v\). The same simple group \(T\) fixes the width throughout this layer. For \(m\ge7\), automorphisms of \(\Alt(m)\) are induced by letter permutations~\cite{DM}.

\run{Following a child}
Start at any fiber with no marks, so \(J_P=N\). Assume \(U(S)\le J_P\le V(S)\). Restriction to the marks has kernel \(U(S)\), since an even permutation fixing every marked letter is even on the complement. Consequently
\begin{equation}\label{eq:markindex}
 U(S)\unlhd J_P,\qquad
 [J_P:U(S)]\ \mid\ \prod_i|S_i|!\le D! .
\end{equation}
At a bounded level \(U(S)\) acts trivially by the choice of \(v\), and the same inclusions hold at the child.

At a large level abbreviate \(\rho=\rho_P\), \(U=U(S)\). Each simple factor of \(U\) has order at least \(|\Alt(m-D)|\). Its image in \(H_P/S_0\) is trivial. Using \eqref{eq:markindex} gives
\begin{gather*}
 \rho(U)\unlhd S_0\le \rho(J_P),\\
 [S_0:\rho(U)]\le[\rho(J_P):\rho(U)]\le D!<|\Alt(t)| .
\end{gather*}
Every proper normal subgroup of \(S_0\) omits a factor, so \(\rho(U)=S_0\). Its nontrivial factor images are commuting simple normal subgroups. Each axis is supplied by exactly one factor and
\[
 \Alt(\Omega_i\setminus S_i)\simeq\Alt(t),
 \qquad t=m-|S_i| .
\]
This isomorphism is induced by a bijection of letters. Pull back the \(a\)-subset chosen on every supplied axis and add those letters to the old marks, giving \(S'\). For the selected child \(P'\),
\[
 U(S')\le U(S)\cap J_{P'}\unlhd J_{P'} .
\]
In factor \(i\) the middle group preserves \(S'_i\) and acts transitively on its complement. Since \(m>2D\), that complement is its unique largest orbit. Normality forces \(J_{P'}\) to preserve it too. We have proved
\[
 U(S')\le J_{P'}\le V(S'),\qquad
 \sum_i (|S'_i|-|S_i|)=a\ell .
\]
At most \(h_0AL_0=D\) letters are added before reaching a point. This closes the induction.

At a leaf the unique largest orbits recover the complements from \(N_x\) itself. The relation \(N_{gx}=gN_xg^{-1}\) therefore transports the marks, including factor permutations.

\run{Adding the layers}
Pull the primitive refinements back to the original orbit and concatenate them. They form one chain, which can be completed to a maximal chain. Each mark increment in a layer of width \(m\) came from a primitive width \(t\ge m-D\). Take \(M_0-D\) above the stabilization threshold in \eqref{eq:K}. For the resulting chain \(\mathcal C\),
\[
 \sum_{j:\,m_j>M_0}d(x_j)
 \le k_{M_0-D}(\mathcal C)\le K .
\]
\end{proof}

Within a fiber write \(d_i=|S_i|\). These sizes are fixed. The alternating groups act transitively on the tuples of sets of those sizes. By orbit--stabilizer, the number of children per tuple is
\[
 \frac{[N:N_x]}{[N:V(S)]}=[V(S):N_x]\le\prod_i d_i! .
\] If the allowed letters in each factor lie on a list of length \(w\), the number of possible children is at most
\begin{equation}\label{eq:children}
 \prod_i \binom w{d_i}d_i!
 =\prod_i (w)_{\underline{d_i}}\le w^{\sum_i d_i}.
\end{equation}
We use \((w)_{\underline d}=\prod_{a=0}^{d-1}(w-a)\). In particular layers with \(m\le M_0\) have bounded branching.

\begin{lemma}[A lift that preserves fixed points]\label{lem:lift}
Fix a prime \(p>\max\{B,D,3\}\). A permutation of \(p\)-power order at any quotient stage lifts to \(G\) fixing every original position above its fixed points.
\end{lemma}

\begin{proof}
\emph{One layer.}
For the quotient \(\pi:G_j\to G_{j+1}\), take any preimage \(z\) of the \(p\)-element \(\sigma\). Write \(|z|=p^\nu r\) with \(p\nmid r\). Choose \(e\) with \mbox{\(re\equiv1\pmod{p^\nu}\)}. Since \mbox{\(|\sigma|\mid p^\nu\)},
\[
 g=z^{re}\quad\Longrightarrow\quad
 \pi(g)=\sigma,\qquad g^{p^\nu}=1 .
\]
In an invariant fiber of size at most \(B<p\), every cycle has length one. In a marked layer let \(\mathcal I_F\) be the indices with nonempty marks in a fixed fiber \(F\). Equivariance gives \(g\mathcal I_F=\mathcal I_F\). Since \(|\mathcal I_F|\le D<p\), \(g\) fixes each index in \(J=\bigcup_F \mathcal I_F\).

\run{The active factors}
Write \(N_J=\prod_{i\in J}\Alt(\Omega_i)\). On each such factor \(g\) induces a unique letter permutation of order dividing \(p^\nu\). These permutations are even since \(p\) is odd. Their product \(c\in N_J\) satisfies
\[
 gug^{-1}=cuc^{-1}\qquad(u\in N_J).
\]
Taking \(u=c\) gives \(gc=cg\). As \(c^{p^\nu}=1\) and \mbox{\(c\in\ker\pi\)}, the corrected lift \(h=c^{-1}g\) satisfies
\[
 h\in C_{G_j}(N_J),\qquad h^{p^\nu}=1,\qquad \pi(h)=\sigma .
\]

In a fixed fiber take \(x\in F\) with marks \(S\). Inactive factors fix \(x\) by \eqref{eq:marks}, so \(F=N_Jx\). Write \(hx=ux\) with \(u\in N_J\). As \(h\) fixes all active letters, \(ux\) has marks \(S\). Thus
\[
 u\in V(S),\qquad u^{D!}\in U(S)\le N_x .
\]
Indeed \(u\) permutes at most \(D\) marks. As \(hu=uh\), we have \(h^q x=u^q x\) for every \(q\ge0\). The cycle length divides both \(D!\) and \(p^\nu\). Since \(p>D\), \(hx=x\). Iterate down to \(G_0\).
\end{proof}

In one factor, the \(p\)-cycles supported on a set of size at least \(p\) generate its alternating group by simplicity. Lift these cycles separately and multiply. Every point whose marks avoid the set is fixed throughout by \eqref{eq:marks} and Lemma~\ref{lem:lift}.

\subsection{Evaluating a lift from a few images}

At a layer of width \(m>M_0\), divide each factor into packets of a fixed even size \(P\ge p\), leaving fewer than \(P\) stationary letters. A packet exchange preserves offsets and is a product of \(P\) transpositions. It is even. Factor it into \(p\)-cycles on the two packets as above. By Lemma~\ref{lem:lift} the product of their lifts fixes every point whose marks avoid both packets.

Set \(b=\binom{D+1}{2}\). In each factor reserve \(b\) packets, or all packets if fewer are available. Call the rest real. Packet labels include the factor. For an original address \(x\) let
\[
 \begin{aligned}
 S(x)&=\{\text{real packets meeting its marks}\},\\
 A(x)&=\{\text{reserve packets meeting its marks}\}.
 \end{aligned}
\]
Several letters in one packet count only once. The lifts of disjoint exchanges need not commute.

\begin{lemma}[The value of a lift at one address]\label{lem:table}
For each partial injection \(F\) of at most \(D\) real packets within factors, and each full real permutation, one can choose a lift \(L_F\) of a completion fixing the reserves and stationary letters. The choices satisfy \(L_\varnothing=1\) and, for every full \(\pi\),
\begin{equation}\label{eq:local}
 A(x)=\varnothing\quad\Longrightarrow\quad
 L_\pi x=L_{\pi|S(x)}x .
\end{equation}
\end{lemma}

\begin{proof}
\emph{Localizing a correction.}
For a set \(Y\) of original positions, write \(G_{(Y)}\) and \(G_{\{Y\}}\) for its pointwise and setwise stabilizers. We use \([u,v]=uvu^{-1}v^{-1}\). Restriction to \(Y\) gives
\begin{equation}\label{eq:commute}
 \begin{aligned}
 G_{(Y)}&\unlhd G_{\{Y\}},\\
 [G_{(Y)},G_{\{Y\}}]&\le G_{(Y)} .
 \end{aligned}
\end{equation}
Thus a commutator fixes \(Y\) pointwise if one entry does and the other preserves \(Y\).

\run{A simultaneous induction}
In every factor with real packets, put \(k\) distinct unused reserves in batch \(k\) for \(1\le k\le D\). This uses \(\sum_{k=1}^D k=b\). Let \(E_k\) contain all reserves except those in batches \(1,\ldots,k\).

Complete each \(F\) on the real packets and lift a decomposition into real exchanges. Denote the lift by \(H_F\), taking \(H_\varnothing=1\). After round \(k\), for every \(F\) and every \(x\) with \mbox{\(S(x)\subseteq\operatorname{dom}F\)}, we require
\begin{equation}\label{eq:round}
 \left.
 \begin{aligned}
 |S(x)|&\le k\\
 A(x)&\subseteq E_k
 \end{aligned}
 \right\}\Longrightarrow H_Fx=H_{F|S(x)}x .
\end{equation}
At \(k=0\) all real exchanges miss \(x\).

\run{One correction}
Use the lifts from round \(k-1\) throughout round \(k\). For \(S=\{P_1,\ldots,P_k\}\subseteq\operatorname{dom}F\), put
\[
 \Gamma_0=H_F^{-1}H_{F|S}.
\]
It fixes the letters in \(S\) and all reserves in projection. If \(R=S(y)\subsetneq S\) and \(A(y)\subseteq E_{k-1}\), then \eqref{eq:round} gives
\[
 H_Fy=H_{F|R}y=H_{F|S}y,
 \qquad \Gamma_0y=y .
\]

Pair each \(P_i\) with a distinct reserve \(Q_i\) of batch \(k\) in its factor. Lift the exchange to \(s_i\) and set
\[
 \Gamma_i=[\Gamma_{i-1},s_i],\qquad C_S=\Gamma_k .
\]
The projections of \(\Gamma_0\) and \(s_1\) commute, so every \(\Gamma_i\) with \(i\ge1\) projects to the identity.

\run{Preserving the correction}
We claim \(\Gamma_i y=\Gamma_0y\) whenever
\[
 S(y)\subseteq S,\qquad
 A(y)\subseteq E_{k-1}\setminus\{Q_1,\ldots,Q_i\}.
\]
For \(i=0\) this is immediate. At stage \(i\), let \(z=s_i^{-1}y\). Since \(Q_i\) was absent,
\[
 \begin{aligned}
 S(z)&\subseteq S\setminus\{P_i\},\\
 A(z)&\subseteq A(y)\cup\{Q_i\}.
 \end{aligned}
\]
Both \(z\) and \(y\) satisfy the preceding stage. Hence \(\Gamma_{i-1}z=\Gamma_0z=z\), and
\[
 \begin{aligned}
 \Gamma_i y
 &=\Gamma_{i-1}s_i\Gamma_{i-1}^{-1}z\\
 &=\Gamma_{i-1}y=\Gamma_0y .
 \end{aligned}
\]

\run{Erasing the correction elsewhere}
If \(|S(x)|\le k\), \(S(x)\ne S\) and \(A(x)\subseteq E_k\), some pair \(P_i,Q_i\) is absent. On the set of all positions missing this pair, \(s_i\) acts trivially and \(\Gamma_{i-1}\) acts setwise. By \eqref{eq:commute}, \(\Gamma_i\) fixes this set pointwise. Later exchanges preserve it, so \(C_Sx=x\). For \(S(x)=S\) with the same reserve condition, the induction gives \(C_Sx=\Gamma_0x\).

\run{Updating the lifts}
Multiply the corrections over \(k\)-subsets of \(\operatorname{dom}F\) in any fixed order. They preserve all supports. On the domain of \eqref{eq:round},
\[
 \begin{aligned}
 H'_Fx&=H_F\Big(\prod_S C_S\Big)x\\
 &=\begin{cases}
 H_Fx,& |S(x)|<k,\\
 H_F(H_F^{-1}H_{F|S(x)})x,& |S(x)|=k
 \end{cases}\\
 &=H_{F|S(x)}x .
 \end{aligned}
\]
For domains smaller than \(k\) the product is empty. At size \(k\) its only correction starts from \(\Gamma_0=1\). Hence \(H_{F|S(x)}=H'_{F|S(x)}\), closing the induction. After round \(D\) put \(L_F=H_F\). Since \(|S(x)|\le D\), \eqref{eq:round} gives \eqref{eq:local}.
\end{proof}

\subsection{One list for the whole computation}\label{sub:sim}

\begin{lemma}[One fixed list of queries]\label{lem:sim}
Under the uniform bounds of Section~\ref{sub:chain}, uniformly over finite alphabets,
\[
 \Rna=O((1+R)^K),\qquad
 \Rna=O((1+Q)^{2K}).
\]
\end{lemma}

\begin{proof}
\emph{One random relabelling.}
Fix \(s_0\ge1\). At a layer of width \(m>M_0\) put
\[
 w=\lfloor m/P\rfloor-b .
\]
Skip the layer if \(w\le s_0\). Otherwise choose independent uniform packet partitions and independent uniform permutations of the \(w\) real packets in each factor. Write \(\mathcal R\) for these choices. Number the lifts \(L_1,\ldots,L_e\) from coarsest to finest and put \(M=L_e\cdots L_1\) in \(G\).

Draw \(g\) independently and uniformly in \(G\). Put \(U=gM\). The ideal algorithm sees the relabelled input only through \(x\mapsto z_{Ux}\). Invariance preserves the label, and for every \(h\in G\),
\[
 \begin{aligned}
 \PP(U=h\mid\mathcal R)
 &=\PP(g=hM^{-1}\mid\mathcal R)\\
 &=|G|^{-1}.
 \end{aligned}
\]
Thus conditioning on the ideal relabelling \(U\) leaves the layer choices independent.

At each layer update the current address \(y\) by Lemma~\ref{lem:table}, using \eqref{eq:local},
\[
 y\longmapsto
 \begin{cases}
 L_{\pi|S(y)}y,& A(y)=\varnothing,\\
 \bot,& A(y)\ne\varnothing .
 \end{cases}
\]
The dummy \(\bot\) is absorbing. Apply \(g\) to the final address unless it is the dummy. Let \(E\) be the set of starts reaching it. Given the earlier layers, each next mark meets a reserve with probability \(bP/m\le b/s_0\). There are at most \(D_0=sh_0D\) marks along a path. Hence for every fixed \(x\),
\begin{equation}\label{eq:reserve}
 \PP(x\in E\mid U)\le D_0b/s_0=:\eta .
\end{equation}

\run{One list}
Allow \(s_0\) image packets in each active factor. Send blank or inconsistent answers to \(\bot\). Put \(w_0=P(s_0+b+1)\). The available letters number at most
\[
 \begin{cases}
 Ps_0+P-1<w_0,&\text{active factor},\\
 m<w_0,&\text{skipped factor}.
 \end{cases}
\]
Finer moves preserve coarser projections. Enumerate children from the terminal orbits by \eqref{eq:children}, then apply \(g\). With \(d_j(O)\) marks on orbit \(O\) at layer \(j\), Lemma~\ref{lem:marks} gives
\begin{equation}\label{eq:list}
 \begin{aligned}
 |\mathcal L|
 &\le C\sum_{O\in X/G}\prod_{j:\,m_j>M_0}w_0^{d_j(O)}\\
 &\le Cs\,w_0^K=O((1+s_0)^K),
 \end{aligned}
\end{equation}
where \(C\) accounts for bounded layers.

\run{Classical queries}
Preselect \(s_0\) images in uniform order without replacement, independently in each active factor. Reuse earlier answers. After \(r\) distinct sources, each unused image for a new source has conditional probability
\[
 \frac{(w-r-1)!}{(w-r)!}=\frac1{w-r}.
\]
Thus taking the next sampled image reproduces the uniform permutation law up to the first reserve. This holds adaptively by conditioning on each history with \(g\), the partitions and independent external data fixed. By \eqref{eq:local}, \(t\) evaluations need at most \(D_0t\) images per factor. Every completed image lies in \(\mathcal L\).

Take \(s_0=\lceil C_1(1+t)\rceil\), \(C_1>D_0\). For fixed input, \(U\) and the ideal coins determine all addresses \(x_j\). Hence \eqref{eq:reserve} gives
\[
 \PP(\text{disagreement})
 \le\sum_{j=1}^t\PP(x_j\in E)\le D_0b/C_1 .
\]
By \eqref{eq:list} the cost is \(O((1+t)^K)\).

\run{Quantum queries}
At source \(i\) the forward call swaps \(\ket\bot\) with \(\ket{\pi(i)}\) and fixes every other response. With \(\ket{d_j}=\ket\bot-\ket j\), it has the form
\[
 P_i=I-\sum_{j=1}^w\one_{\pi(i)=j}\ket{d_j}\bra{d_j}.
\]
Thus \(P_i^2=I\) and each call raises the degree in the image indicators by at most one. Compute the local address, read the input and undo the computation. Use fresh scratch space at each read and a fresh response for every forward image. Each direction uses at most \(D_0\) images. Thus \(q\ge1\) queries take at most \(a=2D_0q\) auxiliary calls.

\run{Reserves}
On an ideal query state \(\ket\psi=\sum_x\ket x\ket{\psi_x}\), the ideal and local oracles \(O,\widetilde O\) agree off \(E\). Orthogonality of the address registers gives
\[
 \begin{aligned}
 \|(\widetilde O-O)\ket\psi\|^2
 &=\sum_{x\in E}\|(\widetilde O-O)\ket x\ket{\psi_x}\|^2\\
 &\le4\sum_{x\in E}\|\psi_x\|^2 .
 \end{aligned}
\]
Given \(U\), the ideal prefix is independent of \(E\). By \eqref{eq:reserve} and normalization,
\[
 \E[\|(\widetilde O-O)\ket\psi\|^2\mid U]
 \le4\eta\sum_x\|\psi_x\|^2=4\eta .
\]
Cauchy--Schwarz and telescoping over ideal prefixes bound the mean norm error by \(2q\sqrt\eta\).

\run{Sampling the images}
Now fix \(g\) and the packet partitions. Purify the independent permutations in separate registers. In one register let \(\Pi_{\le a}\) project onto the span of functions specifying at most \(a\) images. Take
\[
 s_0=\lceil C_2(1+q)^2\rceil\ge4(a+1)^2 .
\]
Every active factor satisfies \(a+1<s_0<w\) and \(3a+2\le w\). For one factor, Huang et al.\ \cite[Lemma 3.3, Eq.~(7)]{HLYZ} give an isometry \(W\) through degree \(a+1\) and a sampled exchange \(\widehat O_i\) with
\[
 \begin{aligned}
 \|(\widehat O_iW-WP_i)\Pi_{\le a}\|
 &\le 2\sqrt{\frac{2}{s_0-a-1}}\\
 &\quad+\frac{60}{\sqrt{w-a}}+\frac{a+1}{w-2a-1}\\
 &\le\frac{\beta}{\sqrt{s_0}},\qquad \beta=5+60\sqrt2 .
 \end{aligned}
\]
Here \(s_0-a-1\), \(w-a\) and \(w-2a-1\) are at least \(s_0/2\), while \(2(a+1)\le\sqrt{s_0}\).

\run{Controlled calls}
Put \(\mathcal W=\bigotimes_f W_f\). On branch \(i\) order the queried factor \(f\) first. Then
\[
 \begin{aligned}
 \Delta&=\widehat O\mathcal W-\mathcal W\mathcal P
         =\sum_i\ket i\bra i\otimes\Delta_i,\\
 \Delta_i&=(\widehat O_iW_f-W_fP_i)
            \otimes\bigotimes_{r\ne f}W_r .
 \end{aligned}
\]
On a dummy branch \(\Delta_i=0\). Restrict the input to degree at most \(a\) in each register. All other factors are isometric there. Thus
\[
 \begin{aligned}
 \Big\|\sum_i\ket i\otimes\Delta_i v_i\Big\|^2
 &=\sum_i\|\Delta_i v_i\|^2\\
 &\le\max_i\|\Delta_i\|^2\sum_i\|v_i\|^2 ,
 \end{aligned}
\]
where the restricted norms are at most \(\beta/\sqrt{s_0}\).

Let \(V_j\) be the common gate before call \(j\). It acts off the database and commutes with \(\mathcal W\). Compare the sampled and exact states after each call by \(e_j=\widehat\psi_j-\mathcal W\psi_j\). Then \(e_0=0\) and
\[
 \begin{aligned}
 e_j&=\widehat O^{(j)}V_j e_{j-1}
       +\Delta^{(j)}V_j\psi_{j-1},\\
 \|e_j\|&\le\|e_{j-1}\|+\frac{\beta}{\sqrt{s_0}}
 \le\frac{j\beta}{\sqrt{s_0}} .
 \end{aligned}
\]
Only the exact prefix \(V_j\psi_{j-1}\) enters \(\Delta^{(j)}\). Its degree is at most \(j-1\) per register. Including reserves, the change in success is at most
\[
 2q\sqrt\eta+\frac{a\beta}{\sqrt{s_0}}
 \le\frac{2\sqrt{D_0b}+2D_0\beta}{\sqrt{C_2}} .
\]

As in the proof of Huang et al.~\cite[Lemma~3.4]{HLYZ}, each \(W_f\) maps the uniform state to the empty database over uniform \(s_0\)-subsets. Calls preserve the subset label and send fresh blanks only to that subset or the blank. For independent factors the database registers tensor together. Tracing them out therefore permits sampling all subsets classically before any read. Retain the scratch space after reversal. Every lookup lies in \(\mathcal L\) or goes to \(\bot\), so the list determines the output probability to fixed precision.

Choose \(C_1,C_2\) so each simulation loses less than \(1/12\) including rounding. Seven independent runs with preselected lists give majority error at most \(\Pr\{\mathrm{Bin}(7,5/12)\ge4\}<1/3\). Equation~\eqref{eq:list} gives both powers. With no active factors the sampling error is zero. Zero queries need no simulation.
\end{proof}

\subsection{Inversion as a count of cells}\label{sub:inv}

Let \(H\) be the pointwise stabilizer of the probes. Choose a permutation \(g_0\) consistent with the transcript. With the observer's coins fixed, the hidden permutation and the source satisfy
\[
 \begin{aligned}
 g&=g_0h,\qquad h\sim\unif(H),\\
 g^{-1}y&=h^{-1}v,\qquad v=g_0^{-1}y .
 \end{aligned}
\]
The source is uniform on \(C=Hv\). A probe \(a\) with answer \(g_0h_0a\) leaves the uniform coset \(g_0h_0H_a\), where \(H_a\) fixes \(a\) in \(H\). The new cell is \(H_a h_0^{-1}v\).

Write \(C/H_a\) for the partition into these orbits. Each answer identifies the cell containing the source. Hence for \(C'\in C/H_a\),
\[
 \PP(\text{next cell}=C'\mid\text{transcript},a)
 =\frac{|C'|}{|C|}.
\]
By backward induction only the subgroup and cell matter. With \(t\) probes left, multiply optimal success by \(|C|\) and call the result \(L_t(H,C)\). At a leaf one guess succeeds with probability \(1/|C|\). The child denominators cancel against the displayed weights. Initially \(y\) selects orbit \(O\) with probability \(|O|/n\). Hence
\begin{equation}\label{eq:leaf}
 \begin{gathered}
 L_0(H,C)=1,\\
 L_{t+1}(H,C)=\max_a\sum_{C'\in C/H_a}L_t(H_a,C'),\\
 I_X(t)=\sum_{O\in X/G} L_t(G,O).
 \end{gathered}
\end{equation}

\begin{lemma}[The growth of the inversion score]\label{lem:inv}
Under the uniform bounds of Section~\ref{sub:chain},
\[
 \sup_{X\in\Fam} I_X(t)=\Theta((1+t)^K).
\]
\end{lemma}

\begin{proof}
\emph{Include the final guess.}
Use Lemma~\ref{lem:sim} with \(s_0\) the least integer satisfying
\[
 s_0\ge (t+1)\max\{1,D_0,2D_0b\}.
\]
In particular \(D_0(t+1)\le s_0\) and \((t+1)\eta\le1/2\). Draw \(U=gM\) as there, independently of the uniform destination \(y\) and the observer's coins \(\omega\).

\run{Condition on the ideal permutation}
Given \(U,y,\omega\), the ideal probes and final guess \(x_{t+1}\) are fixed. Pad shorter runs with ignored probes. Write
\[
 S=\{Ux_{t+1}=y\},\qquad
 B=\bigcup_{j=1}^{t+1}\{x_j\in E\}.
\]
The layer choices remain independent of \(U,y,\omega\). By \eqref{eq:reserve},
\[
 \PP(B\mid U,y,\omega)\le(t+1)\eta .
\]
Since success is fixed under this conditioning,
\begin{equation}\label{eq:survival}
 \begin{aligned}
 \PP(S\cap B^c)
 &=\E[\one_S\PP(B^c\mid U,y,\omega)]\\
 &\ge\tfrac12\PP(S).
 \end{aligned}
\end{equation}

\run{Expose only the requested images}
Now use the stopped transcript of Lemma~\ref{lem:sim}. Evaluate the guess as one more address, without revealing its image to the observer. On \(B^c\) all \(t+1\) evaluations finish. In particular,
\[
 S\cap B^c\ \Longrightarrow\
 y=Ux_{t+1}\in\mathcal L .
\]
The list already includes \(g\) and is sampled independently of \(y\). Therefore
\begin{equation}\label{eq:cover}
 \begin{aligned}
 n\PP(S\cap B^c)
 &\le n\E[\PP(y\in\mathcal L\mid\mathcal L)]\\
 &=\E|\mathcal L| .
 \end{aligned}
\end{equation}
By \eqref{eq:survival}, \eqref{eq:cover} and \eqref{eq:list}, maximizing over observers gives
\[
 I_X(t)\le 2\E|\mathcal L|=O((1+t)^K).
\]

\run{Separating a set of leaves}
Take the chain in \eqref{eq:retained}. At a skipped level retain one child per parent. At a retained level choose \(L\) letters on each axis and keep every child supported on these lists.

Use the recursion \eqref{eq:leaf}. In each cell still meeting the retained leaves, suppose the current parent has been fixed. This holds initially at the root. At a skipped level one probe of a descendant fixes the chosen child. At a retained level, for each chosen tagged letter \(\alpha\), take two children whose tagged sets \(S_1,S_2\) meet only at \(\alpha\). There is room since \(m>L^4\) and \(a,\ell\) are bounded. Probe one descendant of each. Every remaining permutation fixes both sets, so
\[
 g\{\alpha\}=g(S_1\cap S_2)
             =gS_1\cap gS_2=\{\alpha\}.
\]
One probe suffices for singleton supports. All chosen children are now fixed individually. Each new cell meets retained leaves under at most one such child, proving the induction.

Thus distinct retained leaves finish in different cells. The budget counts probes along one path, whereas \eqref{eq:leaf} adds the terminal cells. Hence
\[
 \begin{aligned}
 t_L&\le h_0+2L h_0L_0,\\
 I_X(t_L)&\ge
    \prod_{j:\,m_j>L^4}\binom L{a_j}^{\ell_j}
    \ge c L^K .
 \end{aligned}
\]
For large \(t\) take \(L\) proportional to \(t\) with \(t_L\le t\). For bounded \(t\) use \(I_X(0)\ge1\).
\end{proof}

\subsection{A binary promise against fixed lists}

We first record how an ordinary test is used coherently. Let \(A\) be a purified test retaining its address \(i\), with error at most \(\epsilon\) for every \(i\). Suppress the address and write
\[
 A\ket0=\ket{b_i}\ket{g_i}+\ket{1-b_i}\ket{e_i},
 \qquad \|e_i\|^2\le\epsilon .
\]
Let \(X\) be the bit flip on an answer qubit, and \(C\) the flip controlled by the test bit. For an arbitrary unit answer state \(\ket v\), the good terms cancel in
\[
 \begin{aligned}
 &(C-I\otimes X^{b_i})(A\ket0\otimes\ket v)\\
 &\qquad=\ket{1-b_i}\ket{e_i}
            \otimes(X^{1-b_i}-X^{b_i})\ket v .
 \end{aligned}
\]
Applying \(A^\dagger\) on the test workspace preserves the norm. The bound also holds with an entangled answer, by tensoring with the identity. Let \(\ket{\widetilde\psi_T}\) and \(\ket{\psi_T}\) be the computed and ideal states after \(T\) calls. Orthogonality of the address registers and telescoping give
\begin{equation}\label{eq:clean}
 \|\ket{\widetilde\psi_T}-\ket{\psi_T}\|\le 2T\sqrt\epsilon ,
\end{equation}
using fresh work registers and clean ideal prefixes.

\begin{lemma}[One binary promise for two bounds]\label{lem:binary}
For \(1\le K<\infty\) and each sufficiently large integer \(L\), an invariant binary promise has
\[
 Q=O(L),\qquad R=O(L^2),\qquad \Rna=\Omega(L^{2K}).
\]
\end{lemma}

\begin{proof}
Use the chain in \eqref{eq:retained}. Replicate the remaining construction in every child at a skipped level. Number the retained levels consecutively starting at one. At level \(j\) put
\[
 u_j=\lfloor m_j/L^2\rfloor,\quad
 r_j=a_j\ell_j,\quad c_j=(j-1)\bmod 2 .
\]
Mark \(u_j\) letters on each axis in the reference coordinates of \eqref{eq:transport}. A child selects \(r_j\) letters in total. Starting at the root, let \(v\) count its hits and \(z\) be the desired label. Fill the child by the rule
\[
 \begin{cases}
 c_j,&v=0,\\
 1-c_j,&0<v<r_j,\\
 \text{continue},&v=r_j,\ j\text{ nonfinal},\\
 z,&v=r_j,\ j\text{ final}.
 \end{cases}
\]
A bit in this rule fills all descendants. Keep every other orbit fixed. Take all translates of the two strings. Their weights differ by the positive number of leaves hitting every mark requirement. Such leaves exist since \(m_j>L^4\) gives \(u_j\ge L^2\ge a_j\) on every retained axis. Thus the labels are consistent.

\run{A test at a correct prefix}
Set aside the final level if \(r_j=1\) there. To test a candidate letter, sample a uniform child conditioned only on that letter. Earlier choices on this level do not constrain this test. Read a uniform descendant and report a hit if its bit differs from \(c_j\).

For \(r_j\ge2\), the test is exact unless another letter hits. At nonfinal rank one, a miss gives \(c_j\). A hit gives \(c_{j+1}=1-c_j\) unless the next retained level also hits. Thus a single trial has error at most
\[
 p_j=
 \begin{cases}
 (r_j-1)u_j/(m_j-1),&r_j\ge2,\\
 r_{j+1}u_{j+1}/m_{j+1},&r_j=1.
 \end{cases}
\]
Both estimates use the union bound. Three independent trials give
\[
 \epsilon_j\le3p_j^2=O(L^{-4})
\]
since two trials must fail. Use a common bound \(\epsilon=O(L^{-4})\).

\run{Assembling the child}
Exclude the \(a'\) letters already chosen on the current axis from the candidate list. Its marked fraction is
\[
 \frac{u_j-a'}{m_j-a'}=\Theta(L^{-2}),
 \qquad 0\le a'<a_j .
\]
Choose all \(r_j\) letters before descending. Each search takes \(O(L^2)\) classical trials or \(O(L)\) coherent tests by amplitude amplification~\cite{BHMT}. Measure each choice and use fresh work registers.

At final rank one, fix a descendant per child. Its bit differs from \(c_j\) on a fraction
\[
 \one_{\{z\ne c_j\}}\,u_j/m_j
\]
of children. Search at the positive fraction and verify any witness. Return \(c_j\) if none is found. At higher final rank read a descendant of the assembled child.

Set each ideal search failure below \(1/(10K)\). There are at most \(K\) searches. Along correct prefixes the extra errors sum to at most
\[
 \begin{aligned}
 O(L^2)\epsilon&=O(L^{-2}) &&\text{classically},\\
 O(L)\sqrt\epsilon&=O(L^{-1}) &&\text{by \eqref{eq:clean}} .
 \end{aligned}
\]
Here the state norm bounds the change in success probability. Total error is at most \(1/10+o(1)\).

\run{What a fixed list can see}
Couple both labels by the same uniform translate. Counting leaves, the disagreement fraction is
\[
 \begin{aligned}
 \rho&=\prod_j
 \left(\frac{\binom{u_j}{a_j}}{\binom{m_j}{a_j}}\right)^{\ell_j}\\
 &=\prod_j\prod_{a'=0}^{a_j-1}
       \left(\frac{u_j-a'}{m_j-a'}\right)^{\ell_j}
 =\Theta(L^{-2K}).
 \end{aligned}
\]
Only equal child sizes are used here. By transitivity a preselected list of \(T\) queries touches a disagreement with probability at most \(T\rho\). The two output probabilities must differ by at least \(1/3\), whence
\[
 \frac13\le T\rho,\qquad T=\Omega(L^{2K}).
\]
\end{proof}

\subsection{A lower bound against adaptive reads}

For adaptive classical algorithms we use a different witness. A symbol contains a canonical position and a bit. The tag is available to both algorithms, including on branches carrying no data.

\begin{lemma}[A lower bound from tagged inputs]\label{lem:tag}
If \(1\le K<\infty\), then \(d_*\ge 2K\).
\end{lemma}

\begin{proof}
\emph{Storing an array.}
Again take \eqref{eq:retained}. On each retained axis divide the \(m_j\) letters into \(a_j\) balanced parts and each part into \(L\) balanced classes. Require a valid child to select one letter from each part on each axis. Reading the classes in canonical order gives \(a_j\ell_j\) digits per retained level. By \eqref{eq:retained} the total address count is
\[
 \prod_{j:\,m_j>L^4}L^{a_j\ell_j}
 =L^{\sum_{j:\,m_j>L^4}a_j\ell_j}=L^K .
\]
Each digit string occurs. Store an arbitrary bit at every address. Replicate identical prefixes on all corresponding branches, copy through skipped levels, and assign zero payload to invalid paths.

For data \(z\), let \(p_i(z)\) be the canonical payload at leaf \(i\). Under \(g\in G\) the symbol at a physical leaf \(x\) is
\[
 \bigl(g^{-1}x,p_{g^{-1}x}(z)\bigr).
\]
The full set of tags identifies the permutation. Thus all translates yield a consistent invariant decision. On canonical data each physical query can be answered from at most one fixed logical bit.

\run{Decoding a digit}
A descendant tag identifies the canonical child at its parent. By \eqref{eq:transport}, physical tagged letters are sent to canonical ones by a permutation \(\sigma\) of axes and letters. To locate \(i\), exchange it with \(i'\) on the same axis. Since \(m_j>a_j\), two such children exist. For their canonical sets,
\[
 \begin{aligned}
 \ket{M_i}&=\ket T+\ket{\sigma(i)},\\
 \ket{M_{i'}}&=\ket T+\ket{\sigma(i')},\\
 \ket{M_i}-\ket{M_{i'}}
 &=\ket{\sigma(i)}-\ket{\sigma(i')},
 \end{aligned}
\]
where \(\ket M=\sum_{\alpha\in M}\ket\alpha\) and \(T\) is the common part. The positive entry identifies the letter and its axis. One pair per axis gives the axis permutation. Two tag reads suffice to test membership in any requested class.

\run{Exact search}
The canonical class size is known and \(\sigma\) is bijective. Its physical fraction \(\alpha=\Theta(1/L)\) is known for each digit. With \(\theta=\arcsin\sqrt\alpha\), set
\[
 h=\left\lceil\frac{\pi}{4\theta}-\frac12\right\rceil,\qquad
 \theta_*=\frac{\pi}{4h+2}\le\theta .
\]
Prepare the uniform letter state and a flag with amplitude \(\sin\theta_*/\sqrt\alpha\) on \(\ket1\). Mark a class member only when the flag is one. The initial marked amplitude is \(\sin\theta_*\). After \(h\) amplification rounds \cite{BHMT} it is
\[
 \sin((2h+1)\theta_*)=\sin(\pi/2)=1 .
\]
Control the search by the requested digit. Pad shorter branches with dummy calls. Disjoint parts ensure a valid child. All paths for a given address carry the same bit, even across skipped levels. XOR the bit into the answer and uncompute. Since \(h=O(\sqrt L)\) and \(K\) is bounded, an exact logical read costs \(O(\sqrt L)\) queries.

\run{Transferring the lower bound}
Fix an even \(k\ge2\). Choose the largest power of two \(M\) with \(kM\le L^K\), so
\[
 L^K/(2k)<M\le L^K/k .
\]
Use \(k\) sign tables of length \(M\) and pad the remaining data bits. Let \(D_i\) be the diagonal signs of table \(i\), \(W\) the normalized Walsh matrix and \(\one\) the vector of ones. Put
\[
 F_k=M^{-1}\one^{\mathsf T}D_1WD_2W\cdots WD_k\one .
\]
With \(\delta_k=2^{-5k}\), distinguish \(F_k\ge\delta_k\) from \(|F_k|\le\delta_k/2\). By Bansal and Sinha \cite[Corollary 1.4]{BS} the logical costs obey
\[
 Q_{\rm log}=O_k(1),\qquad
 R_{\rm log}=\Omega_k\bigl((M/\log M)^{1-1/k}\bigr).
\]
Use exact logical reads on the quantum side and restrict classical reads to canonical inputs. Then
\begin{gather*}
 Q=O_k(\sqrt L),\\
 R=\Omega_k\bigl((L^K/\log L)^{1-1/k}\bigr).
\end{gather*}
For any admissible power \(d\), divide the logarithmic comparison by \(\log L\). First let \(L\to\infty\) at fixed \(k\), obtaining \(K(1-1/k)\le d/2\). Then let even \(k\to\infty\).
\end{proof}

\subsection{Families with no finite power}\label{sub:infinite}

\begin{lemma}[When no finite power suffices]\label{lem:infinite}
If a uniform bound of Section~\ref{sub:chain} fails, then \(\kappa=a_2=d_*=\infty\).
\end{lemma}

\begin{proof}
Two elementary comparisons will serve in each case.

For an array of \(2^l\) data bits and \(l\) address bits, return the addressed bit. Couple the labels by a uniform common address, changing only the selected bit. A fixed list of length \(T\) sees the change with probability at most \(T/2^l\). Hence
\begin{equation}\label{eq:lookup}
 R\le l+1,\qquad \Rna\ge 2^l/3 .
\end{equation}

On a tagged table with \(M\) logical entries, use the \(k=2\) problem in Lemma~\ref{lem:tag} with subtables of total length at least \(M/2\). If a logical bit is accessible in \(M^{o(1)}\) queries with vanishing coherent error, the same comparison gives
\begin{equation}\label{eq:tagged}
 Q=M^{o(1)},\qquad R=\Omega(\sqrt{M/\log M}).
\end{equation}
In applying \eqref{eq:tagged}, canonical reads will always cost at most one logical query.

\run{Many orbits}
With \(M\) orbits, replicate one bit per orbit. The resulting data have public addresses. Directly from \eqref{eq:leaf},
\[
 I_X(0)=M .
\]
Both \eqref{eq:lookup} with \(2^l+l\le M\) and the two-table comparison \eqref{eq:tagged} transfer without overhead.

\run{Long chains}
Probe one leaf of a chain of length \(h\ge3\). Its stabilizer preserves that leaf and the \(h\) nonempty sets distinguished by the first level of divergence. Thus \(I_X(1)\ge h+1\).

For tagged tables split the children of each parent into two balanced classes. The successive classes address \(M=2^h\) bits. A descendant tag tests the next digit. The requested class has known fraction at least \(1/3\), so the exact search of Lemma~\ref{lem:tag} takes \(O(1)\) calls per level. Copy the bit and reverse the descent. A logical read costs \(O(h)=M^{o(1)}\) with zero error, as required in \eqref{eq:tagged}.

For binary inputs reserve the last two levels. For \(j=1,\ldots,h-2\), in each active parent at level \(j-1\) retain \(\lfloor b_j/2\rfloor\) of its \(b_j\) children, filling the others with \(c_j=(j-1)\bmod 2\). Each surviving parent has \(B'\ge4\) terminal leaves. For the two labels put \(1-c_{h-2}\) on nested sets of respective sizes
\[
 \lfloor B'/4\rfloor,\qquad \lceil 3B'/4\rceil .
\]
Fill the rest with \(c_{h-2}\). Distinct weights separate the two orbits.

Sample a uniform child and descendant until the bit differs from \(c_j\). This certifies an active child. At least half the next children have opposite inactive color, or we have reached the terminal sample. Thus the conditional success is at least
\[
 \frac{\lfloor b_j/2\rfloor}{b_j}
 \min\left\{\frac12,\frac{\lfloor B'/4\rfloor}{B'}\right\}
 \ge \frac1{21}=:p .
\]
Let \(T_j\) count trials at level \(j\) and \(T=\sum_j T_j\). Fresh samples give
\begin{gather*}
 \E T_j\le\sum_{r\ge0}(1-p)^r=1/p,\\
 \PP\big(T>10(h-2)/p\big)\le \frac{p\,\E T}{10(h-2)}\le\tfrac1{10}.
\end{gather*}
Abort at this cap. A constant number of fresh terminal reads distinguishes densities at most \(1/4\) and at least \(3/4\) with error at most \(1/10\). A common translate has disagreement fraction
\[
 \rho\le\prod_{j=1}^{h-2}\frac{\lfloor b_j/2\rfloor}{b_j}
 \le2^{-(h-2)}.
\]
The coupling in Lemma~\ref{lem:binary} gives
\[
 R=O(h),\qquad \Rna\ge 2^{h-2}/3 .
\]

\run{Small primitive groups}
For each integer \(k\ge2\), take \(c=\eta=1/k\) in the failed order bound. Then
\[
 \log 2\le\log|H|<b^{1/k}/k,
 \qquad b>(k\log 2)^k .
\]
Thus \(b\to\infty\) and \(\log|H|=b^{o(1)}\).

Choose a base \(B_0\) in one parent by adding a child whenever it shrinks the pointwise stabilizer, until \(H_{(B_0)}=1\). Each addition at least halves the order. With \(u=|B_0|\),
\[
 2^u\le |H|,\qquad I_X(u)\ge b .
\]
Indeed, probing a descendant of each base child fixes the parent and then every child. Replicate a tagged table in the reference coordinates of every parent, with one bit per child. Read the \(u\) base tags once. They determine the local permutation. For each logical query, compute the physical address, read the symbol, copy its bit by XOR and reverse the read and address computation. This gives \eqref{eq:tagged} for \(M=b\) at total cost \(u+O(1)=b^{o(1)}\) for a constant number of logical queries.

\run{Binary markers}
Label each canonical child \(0\), \(1\) or free, independently and uniformly. The probability of opposite markers on two distinct children is \(2/9\). Take the least integer \(r\) with \mbox{\((7/9)^{r/3}\le |H|^{-3}\)}. Thus \(r=O(\log|H|)\).

Choose \(r\) disjoint translates of \(B_0\) independently of the markers. If \(A\) is the union so far and \(h\) is uniform in \(H\), transitivity gives
\[
 \E|hB_0\cap A|=\frac{u|A|}{b}
 \le\frac{ru^2}{b}=o(1).
\]
Thus a disjoint translate exists at every choice.

Two distinct maps \(g,h\in H\) to canonical coordinates disagree on each base, since \(h^{-1}g\ne1\). Before seeing the markers, choose one such \(x\) per base. In the edges \(\{gx,hx\}\) each vertex occurs at most twice, once per map. Keeping an edge discards at most three edges including itself, leaving a matching of size at least \(r/3\).

Opposite markers on even one edge distinguish the two maps. By independence on the matching,
\[
 \begin{aligned}
 \PP(\text{some pair has no conflict})
 &\le |H|^2(7/9)^{r/3}\\
 &\le |H|^{-1}=o(1).
 \end{aligned}
\]
The free count has law \(\mathrm{Bin}(b,1/3)\) and exceeds \(b/4\) with probability tending to one. Fix an assignment with both properties.

Store \eqref{eq:lookup} in the free slots with \(l=\lfloor\log_2 b\rfloor-3\). Then \mbox{\(2^l+l\le b/4\)} for large \(b\). Replicate the encoding at every parent and take all translates. Probe one descendant per child in the \(r\) bases. Every wrong orientation conflicts with the true one on a prescribed bit, whatever the payload. Read the address and then its bit. On canonical inputs a fixed list can read only fixed data positions. Thus
\[
 R\le ru+l+1=b^{o(1)},\qquad \Rna=\Omega(b).
\]
Thus every failure yields all three infinite exponents.
\end{proof}

\begin{proof}[Proof of Theorems~\ref{th:even} and~\ref{th:inv}]
Bit inputs form a subclass, and \(Q\le R\le\Rna\). Thus
\[
 a_2\le a_*,\qquad a_2\le b_2\le b_*,
 \qquad d_*\le b_* .
\]
For \(1\le K<\infty\), Lemma~\ref{lem:sim} gives uniform bounds at the stated powers. The single binary family in Lemma~\ref{lem:binary} gives both lower bounds, since
\[
 \Rna=\Omega(L^{2K}),\quad R=O(L^2),\quad Q=O(L).
\]
Together with the tagged inputs of Lemma~\ref{lem:tag}, this yields
\[
 \begin{aligned}
 K&\le a_2\le a_*\le K,\\
 2K&\le b_2\le b_*\le2K,\\
 2K&\le d_*\le b_*=2K .
 \end{aligned}
\]
By Lemma~\ref{lem:inv}, the family supremum grows as \(\Theta((1+t)^K)\), giving \(\kappa=K\).

For \(K=0\), \(|X|\) is uniformly bounded and dominates both \(\Rna\) and \(I_X(t)\). All powers vanish. If a uniform bound fails, \(K=\infty\). Lemma~\ref{lem:infinite} gives \(\kappa=a_2=d_*=\infty\), and the first display forces all remaining claimed powers to be infinite.
\end{proof}

\clearpage
\section{The cost of one quantum query}\label{ap:one}

We reduce the acceptance probability of a one-query algorithm to a bilinear form. Estimating this form gives the classical upper bounds. Correlated sign tables give matching lower bounds. We then show how two actions with identical inversion scores can have different classical costs (Fig.~\ref{fig:single-map}).

\begin{proofmap}
\begin{tikzpicture}[proofmap]
\node[banner,anchor=center] at (56.5,8) {Upper bounds};
\node[banner,anchor=center] at (185.5,8) {Lower bounds};
\draw[lineblue] (0,22)--(113,22) (129,22)--(242,22);
\node[card,minimum height=54pt] (b1) at (56.5,62) {\lid{\ref{lem:reduce}}\\[3pt]A bilinear form\\for one query};
\node[card,minimum height=54pt] (b3) at (185.5,62) {\lid{\ref{lem:gauss}}\\[3pt]The distance between\\transcript laws};
\node[card,minimum height=54pt] (b2) at (56.5,140) {\lid{\ref{lem:bilinear}}\\[3pt]Two ways to estimate\\a bilinear form};
\node[card,minimum height=54pt] (b4) at (185.5,140) {\lid{\ref{lem:flat}}\\[3pt]Two lower bounds\\from one pairing};
\draw[go] (b1)--(b2);
\draw[go] (b3)--(b4);
\draw[go] (b2.south)--(56.5,196);
\draw[go] (b4.south)--(185.5,196);
\node[finish,minimum height=56pt] at (121,224)
 {Theorem~\ref{th:one}\quad Worst case for one quantum query\\[5pt]
 Two batches \(\Theta(\sqrt{N/\log N})\)\quad Fixed list \(\Theta(\sqrt N)\)};
\node[card,fill=white,minimum width=242pt,minimum height=31pt] at (121,275)
 {Corollary~\ref{cor:AA}\quad Walsh promise from \ref{lem:bilinear} and \ref{lem:flat}};
\node[banner,anchor=center] (comparison) at (121,312) {Comparing the two actions};
\draw[lineblue] (0,312)--([xshift=-5pt]comparison.west)
                ([xshift=5pt]comparison.east)--(242,312);
\node[card,minimum width=242pt,minimum height=30pt] at (121,347)
 {\(\S\)\ref{sub:twins}\quad Same cycle types and inversion curves};
\node[card] (b6) at (56.5,391) {\(\S\)\ref{sub:rank}\quad Natural \(X_+\)\\[3pt]Subspace sample};
\node[card] (b7) at (185.5,391) {\(\S\)\ref{sub:pairing}\quad Mixed \(X_-\)\\[3pt]Pairing with \ref{lem:bilinear}, \ref{lem:flat}};
\draw[go] (b6.south)--(56.5,430);
\draw[go] (121,362)--(121,430);
\draw[go] (b7.south)--(185.5,430);
\node[finish,minimum height=47pt] at (121,453.5)
 {Theorem~\ref{th:twins}\quad Classical cost at \(Q=1\)\\[4pt]
 \(X_+\) costs \(O(1)\)\qquad \(X_-\) attains both orders};
\end{tikzpicture}
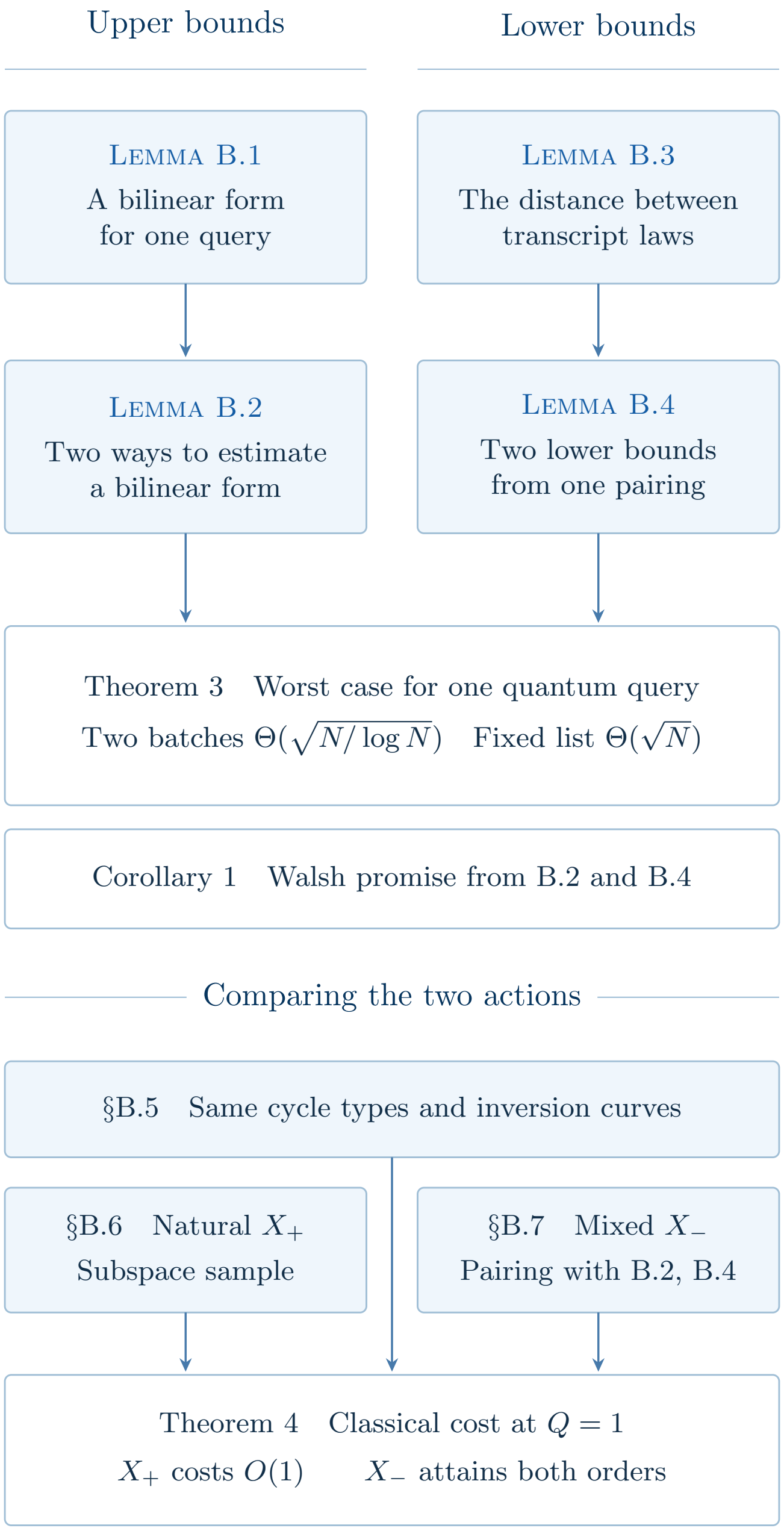
\par\small\caption{Proof dependencies for Theorems~\ref{th:one} and~\ref{th:twins}. Two batches attain the adaptive bound. For large \(m\), only the mixed action realizes both extremal costs at \(Q=1\).}\label{fig:single-map}
\end{proofmap}

\subsection{From one query to a contraction}\label{sub:form}

\begin{lemma}[A bilinear form for one query]\label{lem:reduce}
For a bit algorithm making one query on \(N\) positions put \(A=N+1\). There are a known real contraction \(U\) of order \(n\in[A,2A]\) and a sign vector \(z\) such that
\[
 P(x)=\frac nA F_U(z,z).
\]
Here \(P\) is the acceptance probability and \(F_U(z,z)=z^{\mathsf T}Uz/n\) extends \eqref{eq:F} to contractions. Each entry of \(z\) is a constant or one input sign.
\end{lemma}

\begin{proof}
\emph{Orthogonal components.}
Put \(c_b=\mathrm{enc}(b)\). At real addresses cancel the XOR by \(c_0\). A binary basis change sending \(c_0\oplus c_1\ne0\) to \(e_1\) leaves one bit flip.

Set \(x_i=(-1)^{b_i}\), \(x_0=1\) and \(\ket-=(\ket0-\ket1)/\sqrt2\). Then
\[
 \begin{gathered}
 \Pi_i=\ket i\bra i\otimes\ket-\bra-\otimes I_W
       \quad(1\le i\le N),\\
 \Pi_0=I-\sum_{i=1}^N\Pi_i,\qquad
 O_b=\sum_{i=0}^N x_i\Pi_i .
 \end{gathered}
\]
For the purified prequery state \(\ket\psi\) put \(\ket{w_i}=\Pi_i\ket\psi\), \(p_i=\|w_i\|^2\). Then
\[
 \begin{gathered}
 \langle w_i\mid w_j\rangle=\delta_{ij}p_i,\qquad
 \sum_{i=0}^N p_i=1,\\
 \ket{\psi_x}=O_b\ket\psi=\sum_{i=0}^N x_i\ket{w_i}.
 \end{gathered}
\]

\run{A single contraction}
Take \(r_i=\lceil Ap_i\rceil\) copies of \(x_i\). Their total number satisfies
\[
 A=\sum_i Ap_i\le n=\sum_i r_i\le A+(N+1)=2A .
\]
Omit empty blocks. Label the standard basis of \(\mathbb C^n\) by the copies \(\ket{i,h}\) and put
\[
 \ket{s_i}=\frac1{\sqrt{r_i}}\sum_{h=1}^{r_i}\ket{i,h},
 \qquad
 z=\sum_i\sqrt{r_i}\,x_i\ket{s_i}.
\]
Each entry in block \(i\) equals \(x_i\). To recover the query state from these signs, define
\[
 L=\sum_i\sqrt{\frac A{r_i}}\,\ket{w_i}\bra{s_i}.
\]
Orthogonality removes the cross terms, giving
\[
 \begin{aligned}
 L^\dagger L
 &=A\sum_{i,j}\frac{\langle w_i\mid w_j\rangle}{\sqrt{r_i r_j}}
    \ket{s_i}\bra{s_j}\\
 &=\sum_i\frac{Ap_i}{r_i}\ket{s_i}\bra{s_i}\le I .
 \end{aligned}
\]
Here \(Ap_i\le r_i\) and the \(\ket{s_i}\) are orthonormal. Since \(\langle s_i\mid z\rangle=\sqrt{r_i}\,x_i\),
\[
 Lz=\sqrt A\sum_i x_i\ket{w_i}=\sqrt A\ket{\psi_x}.
\]
Absorb the final unitary into the acceptance effect \(0\le E\le I\). Put \(U=\Re(L^\dagger E L)\) entrywise. Hermiticity makes \(U\) symmetric. For real \(v\), the imaginary terms cancel in pairs, so
\[
 0\le v^{\mathsf T}Uv=\norm{E^{1/2}Lv}^2\le\norm v^2 .
\]
Thus \(U\) is a real contraction independent of the input. Taking \(v=z\) gives
\[
 P(x)=\bra{\psi_x}E\ket{\psi_x}
     =\frac{z^{\mathsf T}Uz}{A}=\frac nA F_U(z,z).\qedhere
\]
\end{proof}

\subsection{The gain from a second batch}

\begin{lemma}[Two ways to estimate a bilinear form]\label{lem:bilinear}
For a known real contraction \(U\) of order \(n\), fix \(x,y\in\{\pm1\}^n\) and \(\eps>0\). The form
\[
 F=\frac1n x^{\mathsf T}Uy
\]
can be estimated within \(\eps\) with probability at least \(2/3\) using \(O_\eps(\sqrt n)\) fixed-list reads or \(O_\eps(\sqrt{n/\log n})\) reads in two batches.
\end{lemma}

\begin{proof}
\emph{Two independent lists.}
Draw \(r\) uniform row indices \(I_a\) and \(r\) uniform column indices \(J_b\), independently with replacement. Average all cross terms,
\[
 Y_{ab}=n x_{I_a}U_{I_a J_b}y_{J_b},\qquad
 \widehat F_0=\frac1{r^2}\sum_{a,b=1}^r Y_{ab}.
\]
For one such term \(Y\) we have
\begin{gather*}
 \E Y=F,\qquad \E Y^2=\|U\|_F^2\le n,\\
 \E[Y\mid I=i]=x_i(Uy)_i,\\
 \E[Y\mid J=j]=y_j(U^{\mathsf T}x)_j .
\end{gather*}
The second moments of the two conditional means are at most \(\|Uy\|^2/n\le1\) and \(\|U^{\mathsf T}x\|^2/n\le1\). If two terms share one slot, their covariance is the variance of the corresponding conditional mean. Terms with disjoint slots are independent. Counting the diagonal and the two types of shared slots gives
\[
 \begin{aligned}
 r^4\Var(\widehat F_0)
 &\le r^2 n+2r^2(r-1),\\
 \Var(\widehat F_0)&\le n/r^2+2/r .
 \end{aligned}
\]
Chebyshev's inequality gives the fixed-list claim.

\run{Choosing the scales}
Use the first batch to select columns and form weights \(D_j\). Their signed average will estimate \(tF\). Put \(L=\ln n\) and
\[
 X=U^{\mathsf T}x,\qquad u_j=tX_j,\qquad
 \frac1n\sum_j u_j^2\le t^2 .
\]
Choose \(\gamma=1/8\) and \(c=\gamma/48\). Then \(2\gamma+4c^2<1/2\) for the variance bound and \(32\cdot9(c/\gamma)^2=1/8\) for the screen. Put
\[
 q=\lceil\sqrt{n/L}\rceil,\quad
 \lambda=c\sqrt{nL/q},\quad t=q\lambda/n .
\]
The second batch stays comparable to the first since
\begin{equation}\label{eq:scale}
 \begin{aligned}
 t\lambda&=q\lambda^2/n=c^2L,\\
 t^2&=c^2qL/n\asymp\sqrt{L/n},\\
 t^{-2}&=n/(c^2 qL)\le q/c^2 .
 \end{aligned}
\end{equation}
Take \(n\) sufficiently large in terms of \(\eps\) alone. Read smaller inputs in full.

\run{Selecting the columns}
Sample \(q\) independent uniform rows. At row \(I\) one answer supplies \(Y_j=nt x_I U_{Ij}\) for all \(j\), with
\[
 \begin{aligned}
 \E Y_j&=t\sum_i x_i U_{ij}=u_j,\\
 \Var(Y_j)&\le nt^2\sum_i U_{ij}^2\le nt^2 .
 \end{aligned}
\]
Split into \(b=\lceil8L\rceil\le9L\) equal groups, discarding the remainder. Eventually \(q\ge2b\), so each group has \(\lfloor q/b\rfloor\ge q/(2b)\) rows. For its mean \(\overline Y_j\), \eqref{eq:scale} and Chebyshev give
\begin{gather*}
 \Var(\overline Y_j)\le 2bnt^2/q=2bc^2L,\\
 \PP(|\overline Y_j-u_j|>\gamma L/4)\le\frac{32bc^2}{\gamma^2L}\le\frac18 .
\end{gather*}
A bad median \(M_j\) requires at least half the groups to fail. Hoeffding and a union bound give
\[
 \PP\Big(\max_j |M_j-u_j|>\gamma L/4\Big)
 \le n e^{-2b(3/8)^2}\le n^{-5/4}.
\]
Keep \(J=\{j:|M_j|\le\gamma L/2\}\). For \(\gamma L/4\ge1\) the good event implies
\begin{equation}\label{eq:screen}
 \{j:|u_j|\le1\}\subseteq J\subseteq\{j:|u_j|\le\gamma L\}.
\end{equation}
Condition on a successful preliminary sample. The next rows are independent of it. Draw both row lists before reading any sign.

\run{A common shift}
Put \(V=\operatorname{diag}(x)U\). To keep two products nonnegative, shift only the entries whose magnitude exceeds \(1/\lambda\),
\[
 C_{ij}=|U_{ij}|\one_{\lambda |U_{ij}|>1},\qquad
 A^\sigma=C+\sigma V,\quad\sigma=\pm1 .
\]
Indeed \(1+\lambda A^\sigma_{ij}\ge0\). On small entries this follows from \(\lambda|U_{ij}|\le1\). On large entries \(C_{ij}=|V_{ij}|\).

Each column of \(C,V\) has norm at most one. Since \(C_{ij}\le\lambda U_{ij}^2\), we also have
\[
 \begin{aligned}
 \max_i\sum_j C_{ij}&\le\lambda\max_i\sum_j U_{ij}^2\le\lambda,\\
 \max_j\sum_i C_{ij}&\le\lambda\max_j\sum_i U_{ij}^2\le\lambda .
 \end{aligned}
\]
Consequently \(\|C\|\le\sqrt{\|C\|_1\|C\|_\infty}\le\lambda\) in operator norm, while \(\|V\|\le1\).

Take independent \(K_i\sim\mathrm{Pois}(q/n)\). First allow every total count. For \(j\in J\) put
\[
 \begin{aligned}
 W_j^\sigma&=e^{-t\sum_i C_{ij}}
                 \prod_i(1+\lambda A^\sigma_{ij})^{K_i},\\
 D_j&=\tfrac12(W_j^+-W_j^-),\\
 Z&=\frac1n\sum_{j\in J}y_jD_j,\qquad
 H=\sum_{j\in J}|D_j|.
 \end{aligned}
\]
Zero powers equal one. Only indices with \(K_i>0\) require a read. The first batch determines the \(D_j\) and \(H\). The quantity \(Z\) still involves the unread signs \(y_j\).

\run{Mean and bias}
For \(K\sim\mathrm{Pois}(q/n)\), the generating function gives \(\E a^K=\exp((q/n)(a-1))\). Thus
\[
 \begin{aligned}
 \E W_j^\sigma
 &=e^{-t\sum_i C_{ij}}\prod_i e^{(q/n)\lambda A^\sigma_{ij}}\\
 &=\exp\Big(t\sum_i(A^\sigma_{ij}-C_{ij})\Big)\\
 &=\exp\Big(\sigma t\sum_i x_iU_{ij}\Big)=e^{\sigma u_j}.
 \end{aligned}
\]
Subtract and add these two means. Positivity gives
\[
 \E D_j=\sinh u_j,\qquad
 \E |D_j|\le \cosh u_j .
\]
On \(J\), Taylor's formula and \eqref{eq:screen} give
\[
 \max\{|\sinh u_j-u_j|,\cosh u_j-1\}
 \le \tfrac12 n^\gamma u_j^2 .
\]
Off \(J\) we have \(|u_j|\le u_j^2\). Separate the two contributions,
\[
 \begin{aligned}
 n(\E Z-tF)
 &=\sum_{j\in J}y_j(\sinh u_j-u_j)
   -\sum_{j\notin J}y_ju_j,\\
 n|\E Z-tF|
 &\le \tfrac12 n^\gamma\sum_{j\in J}u_j^2
       +\sum_{j\notin J}u_j^2 .
 \end{aligned}
\]
Using \(\sum_j u_j^2\le nt^2\) now yields
\begin{equation}\label{eq:bias}
 \begin{aligned}
 |\E Z-tF|&\le(1+n^\gamma/2)t^2=o(t),\\
 \E H&\le\sum_{j\in J}\cosh u_j
          \le n(1+n^\gamma t^2/2).
 \end{aligned}
\end{equation}

\run{Covariance of the shared rows}
The same \(K_i\) enter every column. Write \(A_j^\sigma\) for column \(j\) and set \(s=q\lambda^2/n\). For \(a=A^\sigma_{ij}\), \(b'=A^\tau_{ih}\) and \(r=(1+\lambda a)(1+\lambda b')\), the Poisson formula gives
\[
 \begin{aligned}
 \E r^{K_i}&=\exp\!\bigl((q/n)(r-1)\bigr),\\
 r-1&=\lambda(a+b')+\lambda^2ab'.
 \end{aligned}
\]
On summing the linear terms, the two deterministic shifts cancel,
\[
 t\sum_i(A^\sigma_{ij}+A^\tau_{ih}-C_{ij}-C_{ih})
 =\sigma u_j+\tau u_h .
\]
Multiplying the row expectations now gives
\[
 \begin{aligned}
 \E[W_j^\sigma W_h^\tau]
 &=\exp\big(\sigma u_j+\tau u_h+s\ip{A_j^\sigma}{A_h^\tau}\big),\\
 \operatorname{Cov}(W_j^\sigma,W_h^\tau)
 &=e^{\sigma u_j+\tau u_h}
     \big(e^{s\ip{A_j^\sigma}{A_h^\tau}}-1\big).
 \end{aligned}
\]
The subtraction removes precisely the constant term of the exponential series. Define
\[
 \beta_{j,\sigma}=\tfrac12 y_j\sigma e^{\sigma u_j},\qquad
 w_a=\sum_{j\in J}\sum_{\sigma=\pm1}
          \beta_{j,\sigma}(A_j^\sigma)^{\otimes a}.
\]
Using the Euclidean tensor inner product,
\[
 \begin{aligned}
 \|w_a\|^2
 &=\sum_{j,h\in J}\sum_{\sigma,\tau=\pm1}
     \beta_{j,\sigma}\beta_{h,\tau}
           \ip{A_j^\sigma}{A_h^\tau}^{a}.
 \end{aligned}
\]
All index sums are finite and the exponential series converges absolutely. Hence, including the diagonal \(j=h\),
\begin{equation}\label{eq:var}
 \begin{aligned}
 n^2\Var(Z)
 &=\sum_{j,h\in J} y_jy_h\operatorname{Cov}(D_j,D_h)\\
 &=\sum_{a=1}^\infty \frac{s^a}{a!}\|w_a\|^2 .
 \end{aligned}
\end{equation}

\run{Separating the shift}
For \(a\ge1\) and \(S\subseteq\{1,\ldots,a\}\), let
\[
 B_S\ket j=\bigotimes_{r=1}^a (M_r\ket j),\qquad
 M_r=\begin{cases}
 V,& r\in S,\\
 C,& r\notin S .
 \end{cases}
\]
For \(S\ne\varnothing\), permute a \(V\) slot to the front. Each column of \(C\) and \(V\) has norm at most one, so the remaining tensor \(v_j\) does too. Thus
\[
 \begin{aligned}
 \norm{B_S z}^2
 &=\Big\|(V\otimes I)\sum_j z_j\ket j\otimes v_j\Big\|^2\\
 &\le\norm V^2\sum_j|z_j|^2\norm{v_j}^2
 \le\norm z^2 .
 \end{aligned}
\]
For \(a=1\) take \(v_j=1\). When \(S=\varnothing\), put \(C\) first to get \(\norm{B_\varnothing}\le\lambda\).

Extend \(\beta_\sigma=(\beta_{j,\sigma})_{j\in J}\) by zero. Expanding each tensor power gives
\[
 w_a=\sum_{S\subseteq\{1,\ldots,a\}}
      B_S\big(\beta_++(-1)^{|S|}\beta_-\big).
\]
For each of the \(2^a-1\) nonempty subsets we use the same bound from \eqref{eq:screen},
\[
 \sum_\sigma\norm{\beta_\sigma}\le n^{1/2+\gamma}.
\]
Only the empty subset costs \(\lambda\). For this term, \mbox{\(|u_j|\le\gamma L\)} on \(J\) and \mbox{\(|\sinh u|\le |u|e^{|u|}\)} give
\[
 \begin{aligned}
 \norm{\beta_++\beta_-}^2
 &=\sum_{j\in J}\sinh^2u_j\\
 &\le n^{2\gamma}\sum_j u_j^2\le n^{1+2\gamma}t^2 .
 \end{aligned}
\]
Summing the bounds gives
\[
 \norm{w_a}\le n^{1/2+\gamma}(2^a-1+\lambda t).
\]
Since \mbox{\((u+v)^2\le2(u^2+v^2)\)}, substituting in \eqref{eq:var} with \(s=\lambda t=c^2L\) gives
\[
 \begin{aligned}
 \Var(Z)
 &\le 2n^{-1+2\gamma}\sum_{a\ge1}\frac{s^a}{a!}(4^a+s^2)\\
 &\le 2n^{-1+2\gamma}(e^{4s}+s^2 e^s)\\
 &\le 4n^{-1+2\gamma+4c^2}=o(t^2).
 \end{aligned}
\]
We used \(s^2 e^s\le e^{3s}\) for \(s\ge0\), then \eqref{eq:scale} and \mbox{\(2\gamma+4c^2<1/2\)}.

\run{Reading the second batch}
Cap the first batch before reading the Poisson sample. Since \(\sum_i K_i\sim\mathrm{Pois}(q)\), the exponential Markov bound at \(\log 2\) gives
\[
 \PP\Big(\sum_i K_i>2q\Big)\le e^q 2^{-2q}=(e/4)^q .
\]
On this event abort. This changes the uncapped experiment only on a set of probability \(o(1)\). The first batch now uses at most \(3q\) reads including the preliminary rows.

Return zero when \(H=0\). Otherwise take the second batch to consist of independent draws with
\[
 \ell=\lceil B/t^2\rceil,\qquad
 \PP(j_r=j\mid\mathcal F)=|D_j|/H,
\]
where \(\mathcal F\) records the first batch. Return
\[
 \widehat F=\frac{H}{nt\ell}
    \sum_{r=1}^\ell \operatorname{sgn}(D_{j_r})y_{j_r}.
\]
On a nonaborted run with \(H>0\),
\[
 \begin{aligned}
 \E[\widehat F\mid\mathcal F]
 &=\frac{H}{nt}\sum_{j\in J}
    \frac{|D_j|}{H}\operatorname{sgn}(D_j)y_j=\frac Zt,\\
 \Var(\widehat F\mid\mathcal F)&\le\frac{H^2}{n^2t^2\ell}.
 \end{aligned}
\]
At \(H=0\) both sides of the mean identity vanish. From \eqref{eq:bias} and the variance estimate,
\[
 \begin{aligned}
 \PP(H>100n)&\le (1+n^\gamma t^2/2)/100,\\
 \PP(|Z/t-F|>\eps/2)&=o(1).
 \end{aligned}
\]
On \(H\le100n\) the conditional variance is at most \(10^4/B\). Choose \(B\) so \(4\cdot10^4/(B\eps^2)<1/10\). Chebyshev and the union bound, including screening and aborts, give error below \(1/3\) for large \(n\). Finally
\[
 3q+\ell\le3q+1+Bq/c^2=O_\eps(\sqrt{n/\log n}).
\]
For fixed \(\eps\) all error bounds are uniform over contractions \(U\) and signs \(x,y\), including \(x=y\).
\end{proof}

\subsection{How much a Gaussian transcript reveals}\label{sub:gauss}

For the lower bound we first allow real answers. An algorithm that sees only their signs can be simulated by taking signs after every read. We use the Gaussian distinguishing experiment of Aaronson and Ambainis \cite[Sec.~4.2]{AA}.

\begin{lemma}[The distance between transcript laws]\label{lem:gauss}
Let \(v_1,\ldots,v_M\) be unit vectors with
\[
 |\ip{v_i}{v_j}|\le\mu\qquad (i\ne j).
\]
Under \(P\), distinct indices have independent standard Gaussian answers. Under \(Q'\), index \(i\) returns \(\ip{v_i}{g}\) for one standard Gaussian vector \(g\). Under either law each repeated probe returns its original answer. For the transcript laws of any \(1\le q\le M\) probes,
\[
 \tv(P,Q')\le C_0\mu q\sqrt{1+\log(M/q)}.
\]
For a fixed list the bound is \(C_0\mu q\).
\end{lemma}

\begin{proof}
\emph{The density of a transcript.}
Keep the coins, answer repetitions from memory and pad to \(q\) distinct reads. Recovering the original transcript can only decrease total variation.

If \(\mu=0\) the laws coincide. For \(q\mu>1/2\) the bound with \(C_0=2\) is trivial. Assume \(0<q\mu\le1/2\).

Fix the coins. Each index \(i_j\) depends only on \(a_1,\ldots,a_{j-1}\). For each possible list \(\iota=(i_1,\ldots,i_q)\), let \(D_\iota\) be the set of answer vectors \(a\in\mathbb R^q\) producing it. Put
\[
 V_\iota=[v_{i_1},\ldots,v_{i_q}],\qquad
 G_\iota=V_\iota^{\mathsf T}V_\iota .
\]
The absolute row sums give
\[
 \|G_\iota-I\|\le(q-1)\mu\le\tfrac12 .
\]
Thus \(G_\iota\) is positive definite. Write \(\phi_G\) for the centered Gaussian density with covariance \(G\). For any measurable \(B\),
\[
 \begin{aligned}
 Q'(a\in B,\ \mathrm{list}=\iota)
 &=Q'(V_\iota^{\mathsf T}g\in B\cap D_\iota)\\
 &=\int_{B\cap D_\iota}\phi_{G_\iota}(u)\,\dd u .
 \end{aligned}
\]
Under \(P\) the same integral uses \(\phi_{I}\). The sets \(D_\iota\) partition the answer space. We use joint densities here. Conditioning on the chosen list would introduce a normalization factor.

\run{Cancellation}
On \(D_\iota\) write \(G=G_\iota\) and \(H=G-I\). We have \(G^{-1}\preceq2I\) and, by Hadamard's inequality, \(\det G\le\prod_jG_{jj}=1\).
The identity
\[
 G^{-1}-I=-H+HG^{-1}H
\]
separates the two terms in the log density ratio,
\[
 \begin{aligned}
 2\log\frac{\phi_{I}(a)}{\phi_G(a)}
 &=\log\det G+a^{\mathsf T}(G^{-1}-I)a\\
 &\le-a^{\mathsf T}Ha+(Ha)^{\mathsf T}G^{-1}(Ha).
 \end{aligned}
\]
Let \(\mathcal F_{j-1}\) record the coins and past answers. For \(\ell<j\), the entry \(H_{\ell j}\) is already known, while \(a_j\) is fresh under \(P\). Since \(H_{jj}=0\), the linear term cancels,
\[
 \begin{aligned}
 \E_P[a^{\mathsf T}Ha]
 &=2\sum_{\ell<j}\E_P\!\left[
 a_\ell H_{\ell j}\E_P(a_j\mid\mathcal F_{j-1})\right]\\
 &=0 .
 \end{aligned}
\]
Average over the coins as well. Pinsker's inequality and the bound on \(G^{-1}\) give
\begin{equation}\label{eq:entropy}
 \begin{aligned}
 2\tv(P,Q')^2
 &\le D_{\rm KL}(P\|Q')\\
 &\le\tfrac12\E_P[(Ha)^{\mathsf T}G^{-1}(Ha)]\\
 &\le\E_P\|Ha\|^2 .
 \end{aligned}
\end{equation}
For a fixed list \(H\) is deterministic given the coins. Under \(P\) the conditional covariance is \(I\), so
\[
 \E_P\|Ha\|^2=\E_P\|H\|_F^2\le q(q-1)\mu^2 .
\]
This proves the fixed-list estimate.

\run{Adaptive selection}
For every possible index \(i\), define
\[
 \begin{aligned}
 c_{ij}&=\ip{v_i}{v_{i_j}}-\one_{i=i_j},\\
 Z_i&=\sum_{j=1}^q c_{ij}a_j .
 \end{aligned}
\]
The diagonal subtraction gives \(|c_{ij}|\le\mu\) even when \(i=i_j\). Along each path the indices are distinct, so
\[
 \begin{aligned}
 (Ha)_\ell
 &=\sum_{j=1}^q
   \bigl(\ip{v_{i_\ell}}{v_{i_j}}-\delta_{\ell j}\bigr)a_j\\
 &=Z_{i_\ell},\qquad
 \|Ha\|^2=\sum_{\ell=1}^q Z_{i_\ell}^2 .
 \end{aligned}
\]
The selected labels depend on the answers. We first control a label \(i\) fixed in advance.

\run{Selecting from all rows}
Fix \(i\) before the observations. Put \(s=\mu\sqrt q\). Each \(c_{ij}\) is known before \(a_j\), so for real \(\lambda\),
\[
 \begin{aligned}
 \E_P[e^{\lambda c_{ij}a_j}\mid\mathcal F_{j-1}]
 &=e^{\lambda^2 c_{ij}^2/2}\le e^{\lambda^2\mu^2/2},\\
 \E_P e^{\lambda Z_i}&\le e^{\lambda^2s^2/2}
 \end{aligned}
\]
by iterating backwards. For an independent standard normal \(\xi\), Tonelli gives
\[
 \begin{aligned}
 \E_P e^{Z_i^2/(4s^2)}
 &=\E_\xi\E_P e^{\xi Z_i/(\sqrt2\,s)}\\
 &\le \E_\xi e^{\xi^2/4}
 =\frac1{\sqrt{1-1/2}}=\sqrt2 .
 \end{aligned}
\]
Write \(T_i=Z_i^2/(4s^2)\). The chosen labels are distinct on every path. Jensen's inequality for the exponential, first over paths and then over selected labels, gives
\begin{equation}\label{eq:largest}
 \begin{aligned}
 \exp\!\left(\frac{\E_P\|Ha\|^2}{4qs^2}\right)
 &\le \E_P\exp\!\left(\frac1q\sum_{\ell=1}^q T_{i_\ell}\right)\\
 &\le\frac1q\E_P\sum_{\ell=1}^q e^{T_{i_\ell}}\\
 &\le\frac1q\sum_{i=1}^M\E_P e^{T_i}
 \le\frac{\sqrt2\,M}{q}.
 \end{aligned}
\end{equation}
By \eqref{eq:entropy} and \eqref{eq:largest},
\[
 \tv(P,Q')\le q\mu\sqrt{2\log(\sqrt2\,M/q)} .
\]
Since \(M\ge q\), this suffices with \(C_0=2\).
\end{proof}

\subsection{One hard pairing for both classical costs}

\begin{lemma}[Two lower bounds from one pairing]\label{lem:flat}
Let \(T\) be real orthogonal of order \(D\) with \(\max_{ij}|T_{ij}|\le C/\sqrt D\) for fixed \(C\). For both promises of Section~\ref{sec:single},
\[
 R=\Omega_C(\sqrt{D/\log D}),\qquad
 \Rna=\Omega_C(\sqrt D).
\]
The signed promise has \(Q=1\) for every \(D\ge1\).
\end{lemma}

\begin{proof}
\emph{The phase query.}
For each sign table set \(\ket x=D^{-1/2}\sum_i x_i\ket i\), and likewise for \(y\). A uniform query to their concatenation with response \(\ket-\), followed by a controlled \(T\), gives
\[
 \begin{aligned}
 \ket\psi&=\tfrac1{\sqrt2}(\ket0\ket x+\ket1\ket y),\\
 \ket\phi&=\tfrac1{\sqrt2}(\ket0\ket x+\ket1 T\ket y).
 \end{aligned}
\]
The two branches interfere in the Hadamard basis. Since \(T^{\mathsf T}T=I\),
\[
 \begin{aligned}
 \PP(+)
 &=\|(\bra+\otimes I)\ket\phi\|^2\\
 &=\tfrac14\|\ket x+T\ket y\|^2\\
 &=\tfrac12(1+\Re\bra x T\ket y)\\
 &=\tfrac12(1+F_T(x,y)).
 \end{aligned}
\]
Thus \(|F_T|\ge1/2\) gives the correct sign with probability at least \(3/4\).

\run{Three input laws}
For independent uniform sign tables, the two second moments are both \(I\). Hence
\[
 \begin{aligned}
 D^2\E_0 F_T^2
 &=\E_0\Tr(xx^{\mathsf T}Tyy^{\mathsf T}T^{\mathsf T})\\
 &=\Tr\bigl((\E_0xx^{\mathsf T})T(\E_0yy^{\mathsf T})T^{\mathsf T}\bigr)\\
 &=\Tr(TT^{\mathsf T})=D .
 \end{aligned}
\]
Thus \(\PP_0(|F_T|>1/100)\le 10^4/D\).

For each \(\sigma\in\{+1,-1\}\) draw a standard Gaussian \(g\) in \(\mathbb R^D\) and set
\[
 x=\operatorname{sgn} g,\qquad
 y=\sigma\operatorname{sgn}(T^{\mathsf T}g).
\]
Write \(\theta_{ij}=\arccos T_{ij}\) for the angle between \(e_i\) and \(Te_j\). By rotation invariance their Gaussian projections have opposite signs with probability \(\theta_{ij}/\pi\). Hence
\[
 \begin{aligned}
 \E_+[x_i y_j]
 &=1-2\theta_{ij}/\pi=\tfrac2\pi\arcsin T_{ij},\\
 \E_+ F_T
 &=\frac{2}{\pi D}\sum_{ij}T_{ij}\arcsin T_{ij}\\
 &\ge\frac{2}{\pi D}\sum_{ij}T_{ij}^2=\frac2\pi .
 \end{aligned}
\]
Here \(t\arcsin t\ge t^2\) on \([-1,1]\). For every \(D\), some pair therefore has \(F_T\ge2/\pi>1/2\). Negating \(y\) reverses the score, so both labels occur. Zero queries cannot distinguish them. The measurement above proves \(Q=1\).

\run{Concentration}
Work under the positive law. Replace each sign by \(h_\tau(v)=\max(-1,\min(1,v/\tau))\), writing \(x_\tau,y_\tau,F_\tau\) for the clipped vectors and score. For any four vectors of norm at most \(\sqrt D\),
\[
 \begin{aligned}
 x^{\mathsf T}Ty-u^{\mathsf T}Tv
 &=(x-u)^{\mathsf T}Ty+u^{\mathsf T}T(y-v),\\
 |x^{\mathsf T}Ty-u^{\mathsf T}Tv|
 &\le\sqrt D\,(\|x-u\|+\|y-v\|).
 \end{aligned}
\]
We use this estimate twice. First, \(g\) and \(T^{\mathsf T}g\) have the same law. Each coordinate changes by at most one, only within \(\tau\) of zero. Thus
\[
 \begin{aligned}
 \E_+\|x-x_\tau\|^2
 &=\E_+\|y-y_\tau\|^2\\
 &\le D\,\PP(|g_1|\le\tau)\le D\tau,\\
 \|F_T-F_\tau\|_{L^2}&\le2\sqrt\tau .
 \end{aligned}
\]
Second, varying \(g\) changes each clipped vector at Lipschitz rate at most \(1/\tau\). Gaussian Poincar\'e gives
\[
 \sqrt{\Var(F_\tau)}\le\operatorname{Lip}(F_\tau)
 \le\frac{2}{\tau\sqrt D}.
\]
Centering is an orthogonal projection in \(L^2\). Taking \(\tau=D^{-1/3}\) yields
\[
 \begin{aligned}
 \sqrt{\Var(F_T)}
 &\le\|F_T-F_\tau\|_{L^2}+\sqrt{\Var(F_\tau)}\\
 &\le2\sqrt\tau+\frac{2}{\tau\sqrt D}=4D^{-1/6}.
 \end{aligned}
\]
Since \(2/\pi>3/5\), Chebyshev gives
\[
 \PP_\sigma(\sigma F_T<3/5)
 \le\frac{16D^{-1/3}}{(2/\pi-3/5)^2}=o(1).
\]
The threshold \(3/5\) covers both applications. It exceeds the signed margin \(1/2\) and gives the high case of the usual Walsh promise under the positive law.

\run{Reading the transcript}
Let \(P_0,P_+,P_-\) be the sign transcript laws, including coins. For sign \(\sigma\) apply Lemma~\ref{lem:gauss} to the two bases
\[
 (e_i)_{i=1}^D,\qquad(\sigma Te_j)_{j=1}^D .
\]
Then \(M=2D\) and \(\mu\le C/\sqrt D\). Taking signs cannot increase total variation. For \(1\le q\le 2D\) set \(d_q=\max_{\sigma=\pm}\tv(P_\sigma,P_0)\). We obtain
\[
 d_q\le\frac{2Cq}{\sqrt D}
 \begin{cases}
 1,&\text{fixed list},\\
 \sqrt{1+\log(2D/q)},&\text{adaptive}.
 \end{cases}
\]
For either decision, accept the positive class. Its acceptance probability is at least \(2/3-o(1)\) under the positive law and at most \(1/3+o(1)\) under the alternative. The two error terms allow arbitrary behaviour off the promise. Thus
\[
 \begin{aligned}
 1/3-o(1)&\le\tv(P_+,P_-)\le2d_q,\\
 1/3-o(1)&\le\tv(P_+,P_0)\le d_q
 \end{aligned}
\]
for the signed and usual decisions, respectively. Using \(\log(2D/q)\le\log(2D)\) proves both lower bounds. For \(q>2D\) both lower bounds are immediate.
\end{proof}

\begin{proof}[Proof of Theorem~\ref{th:one} and Corollary~\ref{cor:AA}]
Take the repeated vector \(z\) of Lemma~\ref{lem:reduce}. Estimate \(F_U(z,z)\) to within \(1/24\) by Lemma~\ref{lem:bilinear}. Then
\[
 |\widehat P-P|
 =\frac nA\,|\widehat F-F_U(z,z)|
 \le \frac2{24}=\frac1{12}.
\]
Thresholding at \(1/2\) preserves the decision on successful estimates. For the usual Walsh promise estimate the form directly with tolerance below half the gap. For the lower bounds take the largest power of two \(D\) with \(2D\le N\) and ignore unused bits. The normalized Walsh matrix satisfies Lemma~\ref{lem:flat} and \(2D\le N<4D\), proving the claimed orders.
\end{proof}

\subsection{Equal characters and inversion scores}\label{sub:twins}

Let \(V=\FF_2^m\) and \(S=2^m\). In the notation of Section~\ref{sec:twins}, \((A,B)\) sends \((u,v)\) to \((Au,Bv)\) on both blocks of \(X_+\). On \(X_-\) it acts by
\[
 \begin{aligned}
 (u,\beta)&\longmapsto(Au,B^{-\mathsf T}\beta),\\
 (\alpha,v)&\longmapsto(A^{-\mathsf T}\alpha,Bv).
 \end{aligned}
\]
 The base group is transitive within each block. The involution exchanges the blocks, proving transitivity on each of \(X_+\) and \(X_-\).

\run{Cycle types}
For \(A\in\GL(V)\) write \(f(A)=2^{\dim\ker(A-I)}-1\). On the dual,
\[
 \begin{aligned}
 A^{-\mathsf T}-I&=-A^{-\mathsf T}(A-I)^{\mathsf T},\\
 \operatorname{rank}(A^{-\mathsf T}-I)
 &=\operatorname{rank}(A-I),\\
 f(A^{-\mathsf T})&=f(A).
 \end{aligned}
\]
This is the point and hyperplane equivalence over \(\FF_2\) \cite{Thas}. Thus for \(g=(A,B)\) in the base group,
\[
 \begin{aligned}
 |\mathrm{Fix}_{X_+}(g)|&=2 f(A)f(B),\\
 |\mathrm{Fix}_{X_-}(g)|
 &= f(A)f(B^{-\mathsf T})+f(A^{-\mathsf T})f(B)\\
 &=2 f(A)f(B).
 \end{aligned}
\]
A block exchange fixes no position. This proves equality of the characters on all group elements. Apply it to each power of \(g\). If \(c_d\) counts cycles of length \(d\), then
\[
 c_j(g)=\frac1j\left(|\mathrm{Fix}(g^j)|
                  -\sum_{\substack{d\mid j\\d<j}}d\,c_d(g)\right).
\]
Induction on \(j\) gives equal cycle types.

\run{A single coordinate}
Fix the target block and let \(E\) be one coordinate space, either \(V\) or \(V^*\). Earlier probes in that factor fix pointwise a subspace \(U\le E\) and a space of forms \(L\le E^*\). Every point of \(U\) is fixed. For \(v,w\notin U\) the orbit criterion is
\begin{equation}\label{eq:eval}
 v\sim w\quad\Longleftrightarrow\quad
 \alpha(v)=\alpha(w)\quad(\alpha\in L).
\end{equation}
Necessity follows because the forms are fixed. For sufficiency let \(d=v+w\). Then \(L\) annihilates \(d\) and \(v\notin U+\langle d\rangle\), since otherwise \(v\) or \(w\) would lie in \(U\). Choose \(\phi\) annihilating this sum with \(\phi(v)=1\). Set \(A=I+d\otimes\phi\), where \((d\otimes\phi)x=d\phi(x)\). In characteristic two,
\[
 \begin{aligned}
 A^2&=I+2d\otimes\phi+\phi(d)d\otimes\phi=I,\\
 Au&=u &&(u\in U),\\
 \alpha A&=\alpha+\alpha(d)\phi=\alpha &&(\alpha\in L),\\
 Av&=v+d=w .
 \end{aligned}
\]
This proves \eqref{eq:eval}.

\run{Adaptive cell count}
With \(l\) probes remaining and \(u=\dim U\), define
\[
 B(l,u)=2^u(2^l-1)+1 .
\]
We claim that any cell in this factor yields at most \(B(l,u)\) terminal cells. At \(l=0\) the count is one. A new independent vector adds \(2^u\) points to the pinned span. By \eqref{eq:eval}, the rest of the original cell remains one outer cell if nonempty. A new form splits it into at most two outer cells. For \(l\ge1\),
\[
 \begin{aligned}
 2^u+B(l-1,u+1)
 &=2^u+2^{u+1}(2^{l-1}-1)+1\\
 &=B(l,u),\\
 B(l,u)-2B(l-1,u)&=2^u-1\ge0 .
 \end{aligned}
\]
Dependent probes and singleton cells require no larger count.

After the first probe the stabilizer cannot exchange the blocks. Within either block, stabilizers and cells factor over the two coordinates. For any chosen next probe the sum of child bounds has the form
\[
 \sum_{C_1',C_2'} b_1(C_1') b_2(C_2')
 =\left(\sum_{C_1'} b_1(C_1')\right)
  \left(\sum_{C_2'} b_2(C_2')\right).
\]
For each coordinate use \(b_i(C)=\min\{|C|,B(l,u)\}\) with its current \(l,u\). The children partition \(C\), so their bounds sum to at most \(|C|\) and, by the recurrence, at most \(B(l,u)\). This proves the product bound at each node, even for adaptive probes.

In either target block the first probe pins one point or splits by one evaluation. The respective bounds are
\[
 1+B(t-1,1)=2B(t-1,0)=2^t .
\]
Capping each coordinate by \(S-1\) and summing the two blocks in \eqref{eq:leaf} gives, for \(t\ge1\),
\[
 \begin{aligned}
 I_{X_\pm}(t)
 &\le2\min\{B(t,0),S-1\}^2\\
 &=2\min\{2^t,S-1\}^2 .
 \end{aligned}
\]

To attain the bound use \(\min(t,m)\) probes in the first block, linearly independent on each axis. For \(t<m\), a coordinate of the same type as its pins has \(2^t-1\) nonzero pinned points and one outside orbit. A coordinate of dual type has all \(2^t\) evaluation strings realized on nonzero vectors or forms, since the common kernel has positive dimension. For \(t\ge m\) all \(S-1\) points are fixed. Multiply the two counts and sum over the two blocks. At \(t=0\) transitivity gives one cell.

\subsection{A subspace sample on the natural action}\label{sub:rank}

Let \(p(x)\) be the acceptance probability of a \(q\)-query algorithm on \(X_+\). By the polynomial method \cite{Beals}, \(p\) has degree at most \(d=2q\) in the indicators \(\one_{x_i=b}\). Each oracle matrix element is linear in them. Multiplying \(q\) query matrices gives amplitudes of degree at most \(q\), and their squared moduli have degree at most \(2q\). As an acceptance probability, \(p(x)\) lies in \([0,1]\) even outside the promise.

For \(d\ge m\) read both blocks, at cost \(2(S-1)^2\le2^{2d+1}\). For \(q=0\) the decision is constant. Suppose \(1\le d<m\).

\run{Polynomial in the kernel sizes}
Choose independent uniform linear maps \(A,B:V\to V\) of ranks \(k,l\). Fix a symbol \(b_0\) and define on each block \(h\)
\[
 x^{A,B}(h,u,v)=
 \begin{cases}
  x(h,Au,Bv),&Au\ne0,\ Bv\ne0,\\
  b_0,&\text{otherwise}.
 \end{cases}
\]
We adapt the kernel polynomial method of Childs, Hung and Li \cite[Lemma 4.8]{CHL}. Right multiplication \(A\mapsto AR\) by any \(R\in\GL(V)\) preserves the rank law and sends \(\ker A\) to \(R^{-1}\ker A\). Thus \(\ker A\) is uniform among subspaces of dimension \(m-k\). Take a monomial of \(p\). Its first coordinates span a space \(U\) of dimension at most \(d\). For \(W\le U\) of dimension \(a\), a uniform kernel of size \(z=2^{m-k}\) contains a given independent \(a\)-tuple with probability
\[
 p_W(z)=\PP(W\le\ker A)
        =\prod_{i=0}^{a-1}\frac{z-2^i}{2^m-2^i}.
\]
The product counts ordered independent tuples in the kernel and in \(V\). For the exact intersection probabilities,
\[
 \begin{aligned}
 r_W(z)&=\PP(U\cap\ker A=W),\\
 r_W(z)&=p_W(z)-\sum_{W\subsetneq W'\le U}r_{W'}(z).
 \end{aligned}
\]
Descending induction on dimension bounds each degree by \(\dim U\).

Conditional on this intersection, \(A|_U\) factors through \(U/W\) followed by a uniform injection into \(V\). Indeed left multiplication by invertible maps preserves the conditional law and is transitive on the injections. Their average can be defined at every rank, even if its weight \(r_W(z)\) is zero.

Apply the same argument to the second span with kernel size \(z'=2^{m-l}\). Independence gives the conditional expansion for each monomial \(M\),
\[
 \E M(x^{A,B})=\sum_{W,W'} c_{W,W'}\,r_W(z)\,r'_{W'}(z').
\]
Here \(c_{W,W'}\) is the monomial average over the two injections and does not depend on either rank. Summing the monomials produces a polynomial \(F_x\) of degree at most \(d\) in each variable, with
\[
 F_x(2^{m-k},2^{m-l})=\E_{A,B}p(x^{A,B}).
\]
At \((1,1)\) the maps are invertible. Promise invariance alone then yields
\[
 \begin{aligned}
 f(x)=0&\ \Longrightarrow\ F_x(1,1)\le1/3,\\
 f(x)=1&\ \Longrightarrow\ F_x(1,1)\ge2/3 .
 \end{aligned}
\]

\run{Stable extrapolation}
For \(0\le j\le d\), use nodes \(z_j=2^{m-d+j}\) corresponding to rank \(d-j\). The weight at one is
\[
 w_j=\prod_{i\ne j}\frac{1-z_i}{z_j-z_i}.
\]
As \(z_i>1\), separate the factors at \(j\),
\[
 \begin{aligned}
 |w_j|
 &\le\prod_{i<j}\frac{2^{i-j}}{1-2^{i-j}}
       \prod_{i>j}\frac1{1-2^{j-i}}\\
 &\le 2^{-j(j+1)/2}\prod_{a\ge1}(1-2^{-a})^{-2}.
 \end{aligned}
\]
The product converges since \(\sum_a 2^{-a}<\infty\), and \(W=\sum_j|w_j|\) is bounded by an absolute constant. Interpolate in each variable to obtain
\begin{equation}\label{eq:lagrange}
 F_x(1,1)=\sum_{i,j=0}^d w_iw_j F_x(z_i,z_j).
\end{equation}
Let \(P_i\) project onto the first \(d-i\) coordinates. Draw independent uniform \(L_1,R_1,L_2,R_2\) in \(\GL(V)\). Set
\[
 A_i=L_1P_iR_1,\qquad B_j=L_2P_jR_2.
\]
The two-sided action is transitive at fixed rank. Thus each pair has independent uniform marginals of the prescribed ranks.

All images lie in \(E=\mathrm{im}\,A_0\) and \(F=\mathrm{im}\,B_0\), respectively. Read \((E\setminus\{0\})\times(F\setminus\{0\})\) in both blocks, at cost \(2(2^d-1)^2\). This determines every term in
\[
 Y=\sum_{i,j=0}^d w_iw_j p(x^{A_i,B_j}).
\]
Since \(0\le p\le1\) even off the promise, \eqref{eq:lagrange} gives
\[
 \E Y=F_x(1,1),\qquad |Y|\le W^2 .
\]
Average a constant number of independent copies for error at most \(1/12\) with probability at least \(2/3\). Threshold at \(1/2\). The total cost is \(O(2^{2d})=O(2^{4q})\).

\subsection{An orthogonal pairing on the mixed action}\label{sub:pairing}

\run{The constant direction}
Let \(S=2^m\) and \(a=S^{-1/2}\). For the nonzero vectors and forms of Section~\ref{sec:twins}, write
\[
 \ket p=\frac{\sum_{u\in \mathsf V}\ket u}{\sqrt{S-1}},
 \qquad
 \ket d=\frac{\sum_{\alpha\in \mathsf L}\ket\alpha}{\sqrt{S-1}} .
\]
Deleting the zero row and column of the normalized Walsh matrix leaves \(B\) with
\[
 \bra u B\ket\alpha=a(-1)^{\alpha(u)},\qquad
 B\ket d=-a\ket p .
\]
Each retained row originally summed to zero and lost \(a\). Restoring the zero form gives
\[
 \begin{aligned}
 \bra u BB^{\mathsf T}\ket v
 &=\frac1S\sum_{\alpha\in V^*}(-1)^{\alpha(u+v)}
     -\frac1S\\
 &=\delta_{uv}-\frac1S .
 \end{aligned}
\]
With \(\Pi=\ket p\bra p\), this reads
\[
 BB^{\mathsf T}=(I-\Pi)+a^2\Pi .
\]

\run{Orthogonal completion}
Keep the component perpendicular to \(\ket p\). For \(W=(I-\Pi)B\),
\[
 \begin{aligned}
 W\ket d&=-a(I-\Pi)\ket p=0,\\
 WW^{\mathsf T}&=(I-\Pi)BB^{\mathsf T}(I-\Pi)=I-\Pi .
 \end{aligned}
\]
Replace the missing component by \(\ket p\bra d\). Since \(W\ket d=0\), both cross terms vanish and
\[
 \begin{aligned}
 U&=W+\ket p\bra d,\qquad U\ket d=\ket p,\\
 UU^{\mathsf T}&=WW^{\mathsf T}+\ket p\bra p=I .
 \end{aligned}
\]
The column sums likewise give \(B^{\mathsf T}\ket p=-a\ket d\). Hence
\[
 \begin{aligned}
 U&=B+(1+a)\ket p\bra d,\\
 |U_{u,\alpha}|&\le a+\frac{1+a}{S-1}
            =\frac1{\sqrt S-1}.
 \end{aligned}
\]

\run{The mixed blocks}
For \(D'=(S-1)^2\), index rows by \(\mathsf V\times \mathsf L\) and columns by \(\mathsf L\times \mathsf V\). Set
\[
 \begin{aligned}
 T&=U\otimes U^{\mathsf T},\\
 TT^{\mathsf T}&=(UU^{\mathsf T})\otimes(U^{\mathsf T}U)=I,\\
 \bra{u,\beta}T\ket{\alpha,v}&=U_{u,\alpha}U_{v,\beta}.
 \end{aligned}
\]
For \(S\ge4\), Lemma~\ref{lem:flat} applies with \(C=3\) since
\[
 \sqrt{D'}\max_{i,j}|T_{ij}|
 \le\frac{S-1}{(\sqrt S-1)^2}
 =\frac{\sqrt S+1}{\sqrt S-1}\le3 .
\]

\run{Equivariance}
Write \(R_0(g),R_1(g)\) for the row and column actions of \(g=(A,B')\). The square below commutes.
\[
 \begin{tikzcd}[column sep=3em,row sep=1.6em]
 \mathbb R^{\mathsf L\times \mathsf V}\arrow[r,"T"]\arrow[d,"R_1(g)"']
 &\mathbb R^{\mathsf V\times \mathsf L}\arrow[d,"R_0(g)"]\\
 \mathbb R^{\mathsf L\times \mathsf V}\arrow[r,"T"']
 &\mathbb R^{\mathsf V\times \mathsf L}
 \end{tikzcd}
\]
Indeed, \(g\) preserves both evaluations,
\[
 \begin{aligned}
 (A^{-\mathsf T}\alpha)(Au)&=\alpha(u),\\
 (B'^{-\mathsf T}\beta)(B'v)&=\beta(v).
 \end{aligned}
\]
\noindent For \(i=(u,\beta)\) and \(j=(\alpha,v)\), both Walsh signs and the correction are invariant. Thus
\[
 \begin{aligned}
 \bra i R_0(g)^{\mathsf T}TR_1(g)\ket j
 &=U_{Au,A^{-\mathsf T}\alpha}U_{B'v,B'^{-\mathsf T}\beta}\\
 &=U_{u,\alpha}U_{v,\beta}=\bra i T\ket j .
 \end{aligned}
\]
By orthogonality of \(R_0(g)\),
\[
 R_0(g)^{\mathsf T}TR_1(g)=T
 \iff TR_1(g)=R_0(g)T .
\]

Exchanging blocks gives
\[
 \bra{v,\alpha}T\ket{\beta,u}
 =U_{v,\beta}U_{u,\alpha}
 =\bra{u,\beta}T\ket{\alpha,v}.
\]
Hence the signed promise in \eqref{eq:F} is invariant under the whole group.

\begin{proof}[Proof of Theorem~\ref{th:twins}]
The two actions have the same cycle types and inversion scores by Section~\ref{sub:twins}. The subspace argument of Section~\ref{sub:rank} gives the fixed-list upper bound on \(X_+\). For the mixed action apply Lemmas~\ref{lem:flat} and~\ref{lem:bilinear} to the pairing of Section~\ref{sub:pairing}. Since \(N=2D'\), its signed promise has \(Q=1\) and
\[
 R=\Theta\bigl(\sqrt{N/\log N}\bigr),\qquad
 \Rna=\Theta(\sqrt N).
\]
These are the two extremal orders of Theorem~\ref{th:one}.
\end{proof}
\end{document}